\documentclass[11pt,a4paper]{article}

\usepackage[T1]{fontenc}
\usepackage[utf8]{inputenc}
\usepackage{mathpazo}
\usepackage[final]{microtype}
\usepackage{amsmath,amssymb,mathtools}
\usepackage{amsthm,thmtools}
\usepackage[dvipsnames]{xcolor}
\definecolor{accent}{RGB}{28,68,120}
\definecolor{linkblue}{RGB}{0,84,196}
\usepackage[a4paper,margin=2.75cm,headheight=14pt]{geometry}
\usepackage{graphicx,booktabs,array}
\usepackage[font=small,labelfont={bf,color=accent},labelsep=period,margin=0.5cm]{caption}
\usepackage{titlesec}
\usepackage{enumitem}
\usepackage{fancyhdr}
\usepackage[skins,breakable]{tcolorbox}
\usepackage[colorlinks=true,linkcolor=accent,citecolor=linkblue,urlcolor=linkblue]{hyperref}
\usepackage[capitalise,nameinlink]{cleveref}

\definecolor{softbg}{RGB}{243,246,251}

\titleformat{\section}{\Large\bfseries\color{accent}}{\thesection}{0.9em}{}
\titleformat{\subsection}{\large\bfseries\color{accent}}{\thesubsection}{0.8em}{}
\titleformat{\subsubsection}{\normalsize\bfseries}{\thesubsubsection}{0.7em}{}
\titlespacing*{\section}{0pt}{3.2ex plus 1ex minus .2ex}{1.6ex plus .2ex}
\titlespacing*{\subsection}{0pt}{2.6ex plus 1ex minus .2ex}{1.2ex plus .2ex}

\setlist{itemsep=3pt,topsep=5pt,leftmargin=1.6em}
\allowdisplaybreaks[2]
\numberwithin{equation}{section}

\declaretheoremstyle[headfont=\bfseries\color{accent},bodyfont=\itshape,spaceabove=9pt,spacebelow=9pt,notefont=\normalfont\bfseries,notebraces={(}{)}]{mainstyle}
\declaretheoremstyle[headfont=\bfseries\color{accent},bodyfont=\normalfont,spaceabove=9pt,spacebelow=9pt,notefont=\normalfont\bfseries,notebraces={(}{)}]{defstyle}
\declaretheoremstyle[headfont=\itshape\color{accent},bodyfont=\normalfont,spaceabove=7pt,spacebelow=7pt,notefont=\normalfont\itshape,notebraces={(}{)}]{remstyle}
\declaretheorem[style=mainstyle,numberwithin=section]{theorem}
\declaretheorem[style=mainstyle,sibling=theorem]{proposition}
\declaretheorem[style=mainstyle,sibling=theorem]{lemma}
\declaretheorem[style=mainstyle,sibling=theorem]{corollary}
\declaretheorem[style=defstyle,sibling=theorem]{definition}
\declaretheorem[style=defstyle,sibling=theorem]{convention}
\declaretheorem[style=remstyle,sibling=theorem]{remark}

\newtcolorbox{keybox}{enhanced,breakable,colback=softbg,colframe=accent!55,boxrule=0.5pt,arc=2pt,left=8pt,right=8pt,top=3pt,bottom=3pt}

\newcommand{\Ot}{\tilde\Omega}
\newcommand{\Ob}{\bar\Omega}
\newcommand{\tb}{\bar\theta}
\newcommand{\dg}{^\dagger}
\newcommand{\bR}{b_R}
\newcommand{\bL}{b_L}
\newcommand{\bRd}{b_R^\dagger}
\newcommand{\bLd}{b_L^\dagger}
\newcommand{\bRdp}[1]{b_R^{\dagger #1}}
\newcommand{\bLdp}[1]{b_L^{\dagger #1}}
\newcommand{\AR}{A_R}
\newcommand{\AL}{A_L}
\newcommand{\ARdp}[1]{A_R^{\dagger #1}}
\newcommand{\NR}{N_R}
\newcommand{\NL}{N_L}
\newcommand{\ket}[1]{|#1\rangle}
\newcommand{\bra}[1]{\langle #1|}
\newcommand{\moy}[1]{\langle #1\rangle}
\newcommand{\Hc}{\mathcal H}
\newcommand{\Ff}{\mathcal F_{\rm fin}}
\newcommand{\Dg}{\mathcal D}
\newcommand{\up}[2]{(#1)^{\uparrow}_{#2}}
\newcommand{\dn}[2]{(#1)^{\downarrow}_{#2}}
\newcommand{\aR}{\alpha_R}
\newcommand{\aL}{\alpha_L}
\newcommand{\T}{\mathbb T}
\newcommand{\kB}{k_{\rm B}}
\DeclareMathOperator{\csch}{csch}

\newcommand{\doi}[1]{\href{https://doi.org/#1}{\nolinkurl{doi:#1}}}
\newcommand{\arxiv}[1]{\href{https://arxiv.org/abs/#1}{\nolinkurl{arXiv:#1}}}
\newcommand{\lnk}[2]{\href{#1}{#2}}
\newcommand{\emailA}{seclokaguedezounme@gmail.com}
\newcommand{\emailB}{dine.ousmanesamary@uac.bj}
\newcommand{\emailC}{daniel.sabitakou@uac.bj}

\title{\color{accent}\bfseries The two-dimensional harmonic oscillator on a noncommutative square lattice:\\ spectrum, doublers and coherent states}
\author{Sêcloka Lazare Guedezounme\textsuperscript{1,2}
\and Dine Ousmane Samary\textsuperscript{2}
\and Daniel Sabi Takou\textsuperscript{3,4}}
\date{\small
\textsuperscript{1}Department of Physics and Astronomy, University of the Western Cape, Cape Town 7535, South Africa\\[3pt]
\textsuperscript{2}Faculté des Sciences et Techniques (ICMPA--UNESCO Chair),\\
University of Abomey-Calavi, 072 B.P. 50, Cotonou, Republic of Benin\\[3pt]
\textsuperscript{3}École Polytechnique d'Abomey Calavi, Université d'Abomey Calavi (EPAC-UAC), Bénin \\[3pt]
\textsuperscript{4}Unité  de Recherche en Physique Théorique (URPT),
Institut de Mathématiques et de Sciences Physiques (IMSP),
01 B.P. 613 Porto-Novo, Rep. du Bénin \\[6pt]
E-mails: \href{mailto:\emailA}{\texttt{\emailA}},\ \ \href{mailto:\emailB}{\texttt{\emailB}},\ \ \href{mailto:\emailC}{\texttt{\emailC}}}

\begin{document}
\maketitle
\thispagestyle{empty}

\begin{tcolorbox}[enhanced,colback=softbg,colframe=softbg,arc=2pt,left=12pt,right=12pt,top=8pt,bottom=8pt]
\small
\textbf{\color{accent}Abstract.}\enspace
We study the two-dimensional harmonic oscillator on a square lattice of spacing $\varepsilon$, in a phase space where both coordinates and momenta fail to commute: $[X,Y]=i\theta$ and $[P_x,P_y]=i\tb$. The noncommutative variables are realised by the symmetric Bopp shift, which the lattice symmetry singles out among Bopp shifts. We diagonalise the continuum Hamiltonian with circular ladder operators, give the lattice correction in normal form, and construct dressed ladder operators that diagonalise the Hamiltonian to order $\varepsilon^2$. This yields the spectrum in closed form. A semiclassical argument in quasi-momentum space proves that these formulas are asymptotic to the exact lattice spectrum. With symmetric differences this spectrum has four branches: two reproduce the continuum oscillator, while two are lattice doublers, of frequency $\sqrt{\omega_R\omega_L}$, that contain the ground state whenever $\tb\neq-m^2\omega^2\theta$; the model then does not have the continuum oscillator as its limit. A Wilson term removes the doublers and restores the correct continuum limit, at the price of changing the order-$\varepsilon^2$ kinetic coefficients. On the line $\tb=-m^2\omega^2\theta$ the problem is solved exactly by Mathieu functions. The eigenfunctions are complex Hermite polynomials with explicit polynomial corrections. Coherent states precess like charges in a magnetic field, saturate the noncommutative uncertainty relations on the critical line $\theta\tb=4\hbar^2$, and show Kerr-type collapses and revivals. With symmetric differences, the thermodynamics exhibits a residual entropy and a Schottky anomaly that are absent from the continuum theory.

\medskip
\textbf{\color{accent}Keywords.}\enspace noncommutative quantum mechanics; lattice oscillator; normal forms; semiclassical analysis; complex Hermite polynomials; coherent states; thermodynamics.\\
\textbf{\color{accent}MSC 2020.}\enspace 81Q15, 81Q20, 81R30, 33C45, 81S05.
\end{tcolorbox}

\vspace{1ex}

%=====================================================================
\section{Introduction}\label{sec:intro}
%=====================================================================

\subsection*{Noncommutative space and phase space}

The idea that coordinates might not commute at very short distances is almost as old as quantum field theory. Heisenberg suggested it as a cure for ultraviolet divergences, and Snyder~\cite{Snyder} built the first Lorentz-covariant model of a quantised space-time, soon extended by Yang~\cite{Yang}. The idea was revived when Doplicher, Fredenhagen and Roberts~\cite{DFR} showed that combining quantum mechanics with classical gravity leads to space-time uncertainty relations, naturally encoded in commutators $[x^\mu,x^\nu]=i\theta^{\mu\nu}$. It became central after Seiberg and Witten~\cite{SW} found that the low-energy dynamics of open strings in a background $B$-field is a field theory on such a space. Reviews of noncommutative field theory and its many surprises, such as the mixing of ultraviolet and infrared divergences, can be found in~\cite{DN,Szabo}.

Two lessons from this field motivate the present work. The first is that the harmonic oscillator plays a distinguished role. Langmann and Szabo~\cite{LangmannSzabo} discovered a duality between positions and momenta in noncommutative field theory, which becomes a symmetry when a harmonic potential is added; Grosse and Wulkenhaar~\cite{GrosseWulkenhaar} then showed that precisely this oscillator term makes the noncommutative $\phi^4$ theory renormalisable. The second lesson is that noncommutativity can affect momenta as well as coordinates. Phase-space noncommutativity, $[X,Y]=i\theta$ and $[P_x,P_y]=i\tb$, has been studied extensively in quantum mechanics~\cite{NP,Gamboa,Bastos2008,Zhang2004,Scholtz2009}. It is usually realised on the ordinary Hilbert space by linear \emph{Bopp shifts}, which express $(X,P)$ in terms of canonical variables $(x,p)$. In this setting the isotropic oscillator becomes equivalent to a Landau-type problem~\cite{NP,Gamboa}, it has a critical point at which one degree of freedom decouples~\cite{NP,BNS}, and its coherent states have been constructed~\cite{YinZhang,BenGeloun}.

\subsection*{Lattices, and why they are useful here}

Discreteness is the other classical way of modifying short-distance physics. Since Wilson~\cite{Wilson} and Kogut and Susskind~\cite{KogutSusskind}, the lattice has been the standard non-perturbative regularisation of quantum field theory, together with its well-known subtleties, such as the doubling of fermion species~\cite{NN}. In quantum mechanics, a particle on a lattice is described by difference operators: the lattice momentum is bounded, the canonical commutator is deformed, and the algebra of ladder operators is no longer that of the Heisenberg algebra, much as in the $q$-deformed oscillators~\cite{Biedenharn}. Even the one-dimensional lattice oscillator is a non-trivial problem: its eigenfunctions are Mathieu functions in quasi-momentum space~\cite{Chalbaud}, and it admits no factorisation by lattice ladder operators~\cite{Valiente,Aunola}.

Noncommutativity and lattices have met before, mostly in field theory. Ambjørn, Makeenko, Nishimura and Szabo~\cite{AMNS} showed that noncommutative Yang--Mills theory can be regularised on a lattice and mapped to a twisted matrix model, which made non-perturbative simulations of noncommutative theories possible. In quantum mechanics, by contrast, the interplay of the two modifications is much less explored. Yet a lattice is useful here for at least four reasons.
\begin{enumerate}[label=(\roman*)]
\item \emph{Two distinct short-distance scales.} Noncommutativity introduces a minimal area $\theta$ (and a momentum-space scale $\tb$), while the lattice introduces a minimal length $\varepsilon$ and a \emph{maximal} momentum $\hbar/\varepsilon$. A solvable model in which both are present shows how these scales compete.
\item \emph{A well-defined regularisation.} The lattice is a mathematically well-defined, non-perturbative regularisation: in quasi-momentum space the Hamiltonian becomes a semiclassical differential operator on a torus, whose spectrum can be studied with rigorous methods. As in lattice field theory, it is a faithful regularisation only if its doublers are controlled; we show how this is done here.
\item \emph{Exact numerics.} On a lattice the Hamiltonian is a sparse matrix, so every analytical prediction can be checked by exact diagonalisation.
\item \emph{Physical realisations.} Charged particles in crystals or in quantum dots, and cold atoms in optical lattices with synthetic gauge fields~\cite{Dalibard}, combine a lattice, a trap and an effective magnetic field. Since phase-space noncommutativity acts like a magnetic field, the model describes such systems as well.
\end{enumerate}

\subsection*{The problem and our results}

In a previous paper~\cite{Samary2017}, the noncommutative lattice oscillator was studied perturbatively in $\varepsilon$, and two problems were left open: to find a basis in which the order-$\varepsilon^2$ Hamiltonian is diagonal for arbitrary $(\theta,\tb)$, and to compute the corresponding spectrum for all quantum numbers. We solve both, put the results on a rigorous footing, and extend the analysis to eigenfunctions, coherent states and thermodynamics. The present work also corrects several points of~\cite{Samary2017}: (a) the order-$\varepsilon^2$ correction to the canonical commutator is negative, $[x,p^\varepsilon]=i\hbar\cos\varepsilon k\le i\hbar$; (b) the order-$\varepsilon^2$ Hamiltonian is not diagonal in the basis used there; (c) the shell-wise secular equations of~\cite{Samary2017} mix states with different unperturbed energies, which is the origin of the apparent complex eigenvalues found there (\cref{rem:secular}); (d) the lattice doublers were not considered. Several ingredients are classical and are included, with proofs, because the rest of the paper builds on them: the diagonalisation of the continuum noncommutative oscillator, the Mathieu form of the commutative lattice oscillator~\cite{Chalbaud}, and the complex Hermite polynomials~\cite{Ito,Ghanmi}. The new results are the following.
\begin{itemize}
\item \textbf{Choice of variables.} Within the class of Bopp shifts, the symmetric one is the only one compatible with the symmetry of the square lattice (\cref{prop:C4}).
\item \textbf{Normal form and diagonalisation.} The lattice correction is written in normal order; it obeys a $C_4$ selection rule, and its first-order resonances lie on three curves of the $(\theta,\tb)$ plane. Explicit dressed ladder operators diagonalise the Hamiltonian to order $\varepsilon^2$, giving the spectrum in closed form (\cref{sec:perturbation}).
\item \textbf{Rigorous asymptotics, doublers and their removal.} The first-order formulas are asymptotic to the exact lattice spectrum. With symmetric differences the spectrum has four branches; the two doubler branches have frequency $\sqrt{\omega_R\omega_L}$ and contain the ground state, so that the model does not reduce to the continuum oscillator as $\varepsilon\to0$. A Wilson term removes them (\cref{prop:wilson}). On the line $\tb=-m^2\omega^2\theta$ the problem is solved exactly by Mathieu functions (\cref{sec:spectrum}).
\item \textbf{Eigenfunctions and coherent states.} Eigenfunctions are explicit polynomials times a Gaussian. Coherent states saturate the noncommutative uncertainty relations on the critical line, also on the lattice to first order, and have exact Kerr dynamics (\cref{sec:states}).
\item \textbf{Physics.} We interpret these results and derive the thermodynamics, which, with symmetric differences, shows a residual entropy and a Schottky anomaly (\cref{sec:interpretation}).
\end{itemize}

\subsection*{Status of the statements and plan}

Two kinds of results appear. \emph{Theorems} are exact statements about self-adjoint operators. Statements labelled \emph{formal} are identities between formal power series in $\varepsilon^2$, as in Rayleigh--Schrödinger perturbation theory~\cite{Kato}; since the lattice correction is quartic, these series generally diverge~\cite{BenderWu,Simon1970}. Their meaning is fixed by \cref{thm:asympt}: the first-order formulas are asymptotic to the true eigenvalues as $\varepsilon\to0$, level by level.

\Cref{sec:model} defines the model and diagonalises its continuum part. \Cref{sec:perturbation} treats the lattice correction. \Cref{sec:spectrum} studies the exact lattice spectrum. \Cref{sec:states} constructs eigenfunctions and coherent states. \Cref{sec:interpretation} gives the physical interpretation, and \cref{sec:conclusion} concludes. Technical complements are collected in the appendix.

\section{The model and its exact diagonalisation}\label{sec:model}
%=====================================================================

\subsection{Lattice operators and Hilbert spaces}\label{sec:hilbert}

Let $\varepsilon>0$ be the lattice spacing and $r_0=(x_0,y_0)\in[0,\varepsilon)^2$ an offset. The lattice Hilbert space is $\ell^2(r_0+\varepsilon\mathbb Z^2)$, with scalar product
\[
\langle f|g\rangle=\varepsilon^2\sum_{r\in r_0+\varepsilon\mathbb Z^2}\overline{f(r)}\,g(r).
\]
Positions act by multiplication. The lattice momenta are symmetric differences,
\begin{equation}
p^\varepsilon_xf(x,y)=-\frac{i\hbar}{2\varepsilon}\big[f(x+\varepsilon,y)-f(x-\varepsilon,y)\big],
\label{eq:peps}
\end{equation}
and similarly for $p^\varepsilon_y$. All operators below are built from positions and lattice momenta, so they act on every space $\ell^2(r_0+\varepsilon\mathbb Z^2)$; we write $H^{r_0}_\varepsilon$ for the restriction of a Hamiltonian. The physical lattice model is $r_0=0$.

The same formulas define operators on $L^2(\mathbb R^2)$. This space is a direct integral of lattice spaces,
\[
L^2(\mathbb R^2)\simeq\int^\oplus_{[0,\varepsilon)^2}\ell^2(r_0+\varepsilon\mathbb Z^2)\,dr_0 ,
\]
so the finite-difference Hamiltonian $\hat H_\varepsilon$ on $L^2(\mathbb R^2)$ is $\int^\oplus H^{r_0}_\varepsilon\,dr_0$, and its spectrum is the closure of the union of the spectra of the fibres. On $L^2(\mathbb R^2)$, the lattice momentum is a bounded function of the ordinary momentum $p=-i\hbar\partial$:
\[
p^\varepsilon=\frac\hbar\varepsilon\sin\frac{\varepsilon p}{\hbar}.
\]
The expansions in $\varepsilon$ are performed in this setting (\cref{prop:H}); \cref{sec:rigorous} relates them to the lattice fibres.

\begin{lemma}[Quasi-momentum representation]\label{lem:krep}
The map
\[
f\longmapsto\psi(u)=\frac{\varepsilon}{2\pi}\sum_{j\in\mathbb Z^2}f(r_0+\varepsilon j)\,e^{-ij\cdot u}
\]
is unitary from $\ell^2(r_0+\varepsilon\mathbb Z^2)$ onto $L^2(\T^2)$, where $\T=\mathbb R/2\pi\mathbb Z$. It sends
\begin{equation}
x\longmapsto x_0+i\varepsilon\partial_{u_x},\qquad p^\varepsilon_x\longmapsto\frac\hbar\varepsilon\sin u_x ,
\label{eq:krep}
\end{equation}
and similarly for $y$, where $\partial_u$ has domain $H^1(\T^2)$. In particular $[x,p^\varepsilon_x]=i\hbar\cos u_x$ and $|p^\varepsilon|\le\hbar/\varepsilon$.
\end{lemma}

\begin{proof}
Unitarity is Parseval's identity. A shift $j\mapsto j\pm e_x$ multiplies $\psi$ by $e^{\pm iu_x}$, which gives the formula for $p^\varepsilon_x$. Finally, $i\partial_{u_x}\psi$ is the transform of $j_xf$, and $x=x_0+\varepsilon j_x$.
\end{proof}

\subsection{Noncommutative phase space}

Let $\theta,\tb\in\mathbb R$. The physical variables are defined by
\begin{equation}
X=x-\frac{\theta}{2\hbar}\,p^\varepsilon_y,\qquad Y=y+\frac{\theta}{2\hbar}\,p^\varepsilon_x,\qquad P_x=p^\varepsilon_x+\frac{\tb}{2\hbar}\,y,\qquad P_y=p^\varepsilon_y-\frac{\tb}{2\hbar}\,x .
\label{eq:bopp}
\end{equation}

\begin{lemma}[Lattice algebra]\label{lem:algebra}
Write $c_x=\cos u_x$, $c_y=\cos u_y$ (\cref{lem:krep}) and $I_0=\frac12(c_x+c_y)$. Then
\begin{gather*}
[X,Y]=i\theta I_0,\qquad [P_x,P_y]=i\tb I_0,\qquad [X,P_y]=[Y,P_x]=0,\\
[X,P_x]=i\hbar\Big(c_x+\frac{\theta\tb}{4\hbar^2}c_y\Big),\qquad [Y,P_y]=i\hbar\Big(c_y+\frac{\theta\tb}{4\hbar^2}c_x\Big).
\end{gather*}
At $\varepsilon=0$ these reduce to $[X,Y]=i\theta$, $[P_x,P_y]=i\tb$ and $[X_i,P_j]=i\hbar(1+\theta\tb/4\hbar^2)\delta_{ij}$.
\end{lemma}

\begin{proof}
The operators $x$, $y$, $p^\varepsilon_x$, $p^\varepsilon_y$ commute except for $[x,p^\varepsilon_x]=i\hbar c_x$ and $[y,p^\varepsilon_y]=i\hbar c_y$. Hence
\[
[X,Y]=\frac{\theta}{2\hbar}[x,p^\varepsilon_x]-\frac{\theta}{2\hbar}[p^\varepsilon_y,y]=\frac{i\theta}{2}(c_x+c_y),\qquad
[X,P_x]=[x,p^\varepsilon_x]-\frac{\theta\tb}{4\hbar^2}[p^\varepsilon_y,y].
\]
The other commutators are computed in the same way.
\end{proof}

The lattice discretises the auxiliary canonical variables $(x,p)$, not the physical ones. The model therefore depends on how $(X,P)$ is expressed in terms of $(x,p)$. The next result shows that the symmetry of the lattice fixes this choice.

\begin{proposition}[Uniqueness of the $C_4$-covariant Bopp shift]\label{prop:C4}
Consider realisations of the form
\[
X=x-a\,p^\varepsilon_y,\qquad Y=y+a'p^\varepsilon_x,\qquad P_x=p^\varepsilon_x+b\,y,\qquad P_y=p^\varepsilon_y-b'x,
\]
with real $a,a',b,b'$. Let $\mathcal C$ be the lattice rotation $(x,y,p^\varepsilon_x,p^\varepsilon_y)\mapsto(-y,x,-p^\varepsilon_y,p^\varepsilon_x)$. Assume that
\begin{enumerate}[label=(\roman*)]
\item at $\varepsilon=0$, $[X,Y]=i\theta$ and $[P_x,P_y]=i\tb$;
\item $\mathcal C$ acts on the physical variables as the same rotation, $(X,Y,P_x,P_y)\mapsto(-Y,X,-P_y,P_x)$.
\end{enumerate}
Then $a=a'=\theta/2\hbar$ and $b=b'=\tb/2\hbar$, which is \cref{eq:bopp}.
\end{proposition}

\begin{proof}
Applying $\mathcal C$ to $X=x-ap^\varepsilon_y$ gives $-y-ap^\varepsilon_x$, which must equal $-Y=-y-a'p^\varepsilon_x$; hence $a=a'$. Likewise $\mathcal C(P_x)=-p^\varepsilon_y+bx$ must equal $-P_y=-p^\varepsilon_y+b'x$, so $b=b'$. Condition (i) then gives $\hbar(a+a')=\theta$ and $\hbar(b+b')=\tb$.
\end{proof}

\begin{remark}[Dependence on the representation]\label{rem:repdep}
At $\varepsilon=0$, all realisations of the algebra with $\theta\tb\neq4\hbar^2$ are related by linear canonical transformations, implemented by metaplectic unitaries. On the lattice this is no longer the case, because such transformations do not preserve $\varepsilon\mathbb Z^2$. The lattice model is therefore defined by a choice of auxiliary variables, and \cref{prop:C4} singles out the symmetric Bopp shift within the Bopp class. More general linear realisations (with rescalings of $x$ and $p$, or mixing terms compatible with $C_4$) are not classified here. The continuum results of \cref{sec:model} do not depend on this choice, since such realisations are unitarily equivalent at $\varepsilon=0$; the lattice corrections of \cref{sec:perturbation,sec:spectrum} do. All results below refer to the symmetric Bopp shift. On the critical line $\theta\tb=4\hbar^2$ the map $(x,p)\mapsto(X,P)$ is not invertible (its determinant is $(1-\theta\tb/4\hbar^2)^2$); see \cref{rem:hidden}.
\end{remark}

\subsection{The Hamiltonian and its parameters}

We consider the oscillator
\[
H_\varepsilon=\frac{1}{2m}\big(P_x^2+P_y^2\big)+\frac{m\omega^2}{2}\big(X^2+Y^2\big)
\]
and introduce the dimensionless parameters
\begin{equation}
\Omega^2=1+\frac{m^2\omega^2\theta^2}{4\hbar^2},\qquad \Ob^2=1+\frac{\tb^2}{4m^2\hbar^2\omega^2},\qquad \Ot=\frac{\tb+m^2\omega^2\theta}{2\hbar}.
\label{eq:Omegas}
\end{equation}

\begin{proposition}[The lattice Hamiltonian]\label{prop:H}
Exactly,
\begin{equation}
H_\varepsilon=\frac{\Omega^2}{2m}\big[(p_x^\varepsilon)^2+(p_y^\varepsilon)^2\big]+\frac{m\omega^2\Ob^2}{2}\big(x^2+y^2\big)+\frac{\Ot}{m}\big(y\,p_x^\varepsilon-x\,p_y^\varepsilon\big).
\label{eq:Hexact}
\end{equation}
On $L^2(\mathbb R^2)$, for every Schwartz function $\psi$, $\|(\hat H_\varepsilon-H_0-\varepsilon^2W)\psi\|\le C_\psi\,\varepsilon^4$, where
\begin{align}
H_0&=\frac{\Omega^2}{2m}\big(p_x^2+p_y^2\big)+\frac{m\omega^2\Ob^2}{2}\big(x^2+y^2\big)+\frac{\Ot}{m}\big(y\,p_x-x\,p_y\big),\label{eq:H0}\\
W&=-\frac{1}{6m\hbar^2}\Big[\Omega^2\big(p_x^4+p_y^4\big)+\Ot\,\big(y\,p_x^3-x\,p_y^3\big)\Big].\label{eq:W}
\end{align}
\end{proposition}

\begin{proof}
Since $y$ commutes with $p^\varepsilon_x$ and $x$ with $p^\varepsilon_y$,
\begin{align*}
P_x^2+P_y^2&=(p^\varepsilon_x)^2+(p^\varepsilon_y)^2+\frac{\tb}{\hbar}\big(y\,p^\varepsilon_x-x\,p^\varepsilon_y\big)+\frac{\tb^2}{4\hbar^2}\big(x^2+y^2\big),\\
X^2+Y^2&=x^2+y^2+\frac{\theta}{\hbar}\big(y\,p^\varepsilon_x-x\,p^\varepsilon_y\big)+\frac{\theta^2}{4\hbar^2}\big[(p^\varepsilon_x)^2+(p^\varepsilon_y)^2\big].
\end{align*}
Collecting coefficients gives \cref{eq:Hexact}; the coefficient of the angular term is $\frac{\tb}{2m\hbar}+\frac{m\omega^2\theta}{2\hbar}=\frac{\Ot}{m}$.

\par We now expand in $\varepsilon$. On $L^2(\mathbb R^2)$, $p^\varepsilon=(\hbar/\varepsilon)\sin(\varepsilon p/\hbar)$, and $|\sin s-s+s^3/6|\le s^5/120$. In Fourier space,
\[
\Big|p^\varepsilon-p+\frac{\varepsilon^2p^3}{6\hbar^2}\Big|\le\frac{\varepsilon^4|p|^5}{120\hbar^4}
\]
pointwise, with similar bounds for $(p^\varepsilon)^2$. Multiplication by $x$, $y$ and by polynomials in $p$ preserves the Schwartz space, so the remainder applied to $\psi$ has norm $O(\varepsilon^4)$.
\end{proof}

\paragraph{Derived parameters.}

Throughout the paper we use the frequencies and scales
\begin{equation}
W_0=\Omega\Ob\omega,\qquad \omega_{R,L}=W_0\mp\frac{\Ot}{m},\qquad \nu=\frac{\Ot}{mW_0},\qquad \lambda^2=\frac{\hbar\Omega}{m\Ob\omega},\qquad \mu=\frac{\varepsilon^2}{\lambda^2},
\label{eq:params}
\end{equation}
and the couplings $g=m\Ob^2\omega^2$ and $c=\Ot\Ob\omega/\Omega$. The symbol $W_0$ always denotes this frequency; the diagonal part of $W$ will be denoted $\Dg$. The small parameter of the problem is $\mu$, the squared ratio of the lattice spacing to the oscillator length.

\begin{lemma}\label{lem:id}
\begin{enumerate}[label=(\alph*)]
\item $\omega_R\,\omega_L=W_0^2(1-\nu^2)=\omega^2\big(1-\theta\tb/4\hbar^2\big)^2$. Hence $|\nu|\le1$, with equality if and only if $\theta\tb=4\hbar^2$, and $\omega_R,\omega_L\ge0$.
\item $c=g\nu$ and $\varepsilon^2g=\hbar W_0\,\mu$.
\item $c-g=-\dfrac{m\Ob\omega}{\Omega}\,\omega_R$ and $c+g=\dfrac{m\Ob\omega}{\Omega}\,\omega_L$.
\end{enumerate}
\end{lemma}

\begin{proof}
(a) Put $a_1=m^2\omega^2\theta^2/4\hbar^2$ and $b_1=\tb^2/4m^2\hbar^2\omega^2$. Then
\[
W_0^2=\omega^2(1+a_1)(1+b_1),\qquad \frac{\Ot^2}{m^2}=\omega^2\Big(a_1+b_1+\frac{\theta\tb}{2\hbar^2}\Big).
\]
Since $a_1b_1=\theta^2\tb^2/16\hbar^4$, the difference is $\omega^2(1-\theta\tb/4\hbar^2)^2\ge0$. As $\omega_R+\omega_L=2W_0>0$, both frequencies are non-negative.
(b) $c/g=\Ot/(m\Omega\Ob\omega)=\nu$, and $\varepsilon^2g/(\hbar W_0)=\varepsilon^2m\Ob\omega/(\hbar\Omega)=\mu$.
(c) $c-g=\frac{m\Ob\omega}{\Omega}\big(\frac{\Ot}{m}-W_0\big)$, and similarly for $c+g$.
\end{proof}

%=====================================================================
\subsection{Exact diagonalisation of the continuum Hamiltonian}\label{sec:H0}
%=====================================================================

\begin{theorem}\label{thm:H0}
Define, for $j=x,y$,
\[
b_j=\frac{m\omega\Ob\,x_j+i\Omega\,p_j}{\sqrt{2\hbar m\omega\Omega\Ob}},\qquad
\bR=\frac{b_x-ib_y}{\sqrt2},\qquad \bL=\frac{b_x+ib_y}{\sqrt2}.
\]
Then $[\bR,\bRd]=[\bL,\bLd]=1$, all other commutators among $\bR,\bRd,\bL,\bLd$ vanish, and
\begin{keybox}
\begin{equation}
H_0=\hbar\omega_R\big(\NR+\tfrac12\big)+\hbar\omega_L\big(\NL+\tfrac12\big),\qquad L_z=x\,p_y-y\,p_x=\hbar\,(\NR-\NL).
\label{eq:H0diag}
\end{equation}
\end{keybox}
\noindent The spectrum of $H_0$ is $\{\hbar\omega_R(n_R+\frac12)+\hbar\omega_L(n_L+\frac12):\ n_R,n_L\in\mathbb N\}$, with eigenvectors $\ket{n_R,n_L}=(\bRd)^{n_R}(\bLd)^{n_L}\ket{0,0}/\sqrt{n_R!\,n_L!}$. In the notation of~\cite{Samary2017}, $\bR=b_-$ and $\bL=b_+$.
\end{theorem}

\begin{proof}
With $A=m\omega\Ob\,x_j$ and $B=\Omega\,p_j$, we have $[A+iB,A-iB]=-2i[A,B]=2\hbar m\omega\Omega\Ob$, so $[b_j,b_j\dg]=1$. Then
\[
[\bR,\bRd]=\tfrac12\big[b_x-ib_y,\,b_x\dg+ib_y\dg\big]=1,\qquad [\bR,\bLd]=\tfrac12\big[b_x-ib_y,\,b_x\dg-ib_y\dg\big]=0,
\]
and the other commutators are similar.

\par Solving for positions and momenta,
\begin{equation}
x_j=\frac{\lambda}{\sqrt2}\big(b_j+b_j\dg\big),\qquad p_j=\frac{i\hbar}{\sqrt2\,\lambda}\big(b_j\dg-b_j\big).
\label{eq:xp}
\end{equation}

\par For the isotropic part, since $\frac{\Omega^2}{2m}\cdot\frac{\hbar^2}{2\lambda^2}=\frac{m\omega^2\Ob^2}{2}\cdot\frac{\lambda^2}{2}=\frac{\hbar W_0}{4}$,
\[
\frac{\Omega^2}{2m}p_j^2+\frac{m\omega^2\Ob^2}{2}x_j^2=\frac{\hbar W_0}{4}\Big[\big(b_j+b_j\dg\big)^2-\big(b_j\dg-b_j\big)^2\Big]=\hbar W_0\Big(b_j\dg b_j+\frac12\Big).
\]

\par For the angular momentum, by \cref{eq:xp}, $x\,p_y-y\,p_x=i\hbar\big(b_xb_y\dg-b_x\dg b_y\big)$, while a direct computation gives $\NR-\NL=i\big(b_y\dg b_x-b_x\dg b_y\big)$ and $\NR+\NL=b_x\dg b_x+b_y\dg b_y$.

\par Putting everything together, $H_0=\hbar W_0(\NR+\NL+1)-\frac{\hbar\Ot}{m}(\NR-\NL)$, which is \cref{eq:H0diag}.
\end{proof}

%=====================================================================
\section{The lattice perturbation: normal form and diagonalisation}\label{sec:perturbation}

\subsection{Normal form}\label{sec:normal}
%=====================================================================

We now write $W$ in terms of the circular ladder operators. We use the notation
\[
N=\NR+\NL,\qquad K_+=\bRd\bLd,\qquad K_-=\bR\bL,\qquad \sigma=\hbar/\lambda .
\]

\begin{lemma}\label{lem:complex}
With $p_\pm=p_x\pm ip_y$ and $z=x+iy$,
\[
p_+=i\sigma\big(\bRd-\bL\big),\qquad p_-=-i\sigma\big(\bR-\bLd\big),\qquad z=\lambda\big(\bRd+\bL\big),\qquad z\dg=\lambda\big(\bR+\bLd\big),
\]
and $[p_+,p_-]=[z,p_+]=[z\dg,p_-]=0$.
\end{lemma}

\begin{proof}
From the definitions, $b_x+ib_y=\sqrt2\,\bL$ and $b_x\dg+ib_y\dg=\sqrt2\,\bRd$; insert these into \cref{eq:xp}. For instance, $[z,p_+]=[x,p_x]-[y,p_y]=0$.
\end{proof}

\begin{lemma}\label{lem:pp}
\[
\frac{(p_+p_-)^2}{\sigma^4}=(N+1)(N+2)+2\NR\NL-K_+(2N+4)-(2N+4)K_-+K_+^2+K_-^2 .
\]
\end{lemma}

\begin{proof}
By \cref{lem:complex}, $p_+p_-=\sigma^2(\bRd-\bL)(\bR-\bLd)=\sigma^2(N+1-K_+-K_-)$. We square this expression using
\[
NK_+=K_+(N+2),\quad K_-N=(N+2)K_-,\quad K_+K_-=\NR\NL,\quad K_-K_+=(\NR+1)(\NL+1).
\]
They give $(N+1)K_++K_+(N+1)=K_+(2N+4)$, the same relation for $K_-$, and $K_+K_-+K_-K_+=2\NR\NL+N+1$. Finally $(N+1)^2+N+1=(N+1)(N+2)$.
\end{proof}

\begin{lemma}\label{lem:D}
Let $D=y\,p_x^3-x\,p_y^3$. Then $D=-\frac{\hbar\sigma^2}{8}\big[Q_4+3(M_1+M_2)\big]$, where
\begin{align*}
Q_4&=\bRdp4-2\bRdp3\bL+2\bRd\bL^3-\bL^4+\bR^4-2\bLd\bR^3+2\bLdp3\bR-\bLdp4,\\
M_1+M_2&=2(\NR-\NL)(N+1)+2K_+(\NL-\NR)+2(\NL-\NR)K_- .
\end{align*}
\end{lemma}

\begin{proof}
We first pass to complex variables. With $x=\frac12(z+z\dg)$, $y=\frac1{2i}(z-z\dg)$, $p_x=\frac12(p_++p_-)$, $p_y=\frac1{2i}(p_+-p_-)$, and positions kept on the left,
\begin{align*}
D&=-\frac{i}{16}\Big[(z-z\dg)(p_++p_-)^3+(z+z\dg)(p_+-p_-)^3\Big]\\
&=-\frac i8\Big[zp_+^3-z\dg p_-^3+3\big(zp_+p_-^2-z\dg p_+^2p_-\big)\Big].
\end{align*}

\par Consider first the quartic terms. Since $\bRd$ and $\bL$ commute, \cref{lem:complex} gives
\[
zp_+^3=-i\lambda\sigma^3\big(\bRd+\bL\big)\big(\bRd-\bL\big)^3=-i\hbar\sigma^2\big(\bRdp4-2\bRdp3\bL+2\bRd\bL^3-\bL^4\big),
\]
so that $zp_+^3-z\dg p_-^3=-i\hbar\sigma^2Q_4$.

\par The mixed terms are handled in the same way: $zp_+p_-^2=-i\hbar\sigma^2M_1$ and $z\dg p_+^2p_-=i\hbar\sigma^2M_2$, with
\[
M_1=\big(\bRdp2-\bL^2\big)\big(\bR-\bLd\big)^2,\qquad M_2=\big(\bR+\bLd\big)\big(\bRd-\bL\big)^2\big(\bR-\bLd\big).
\]

\par It remains to bring $M_1$ and $M_2$ to normal order. For $M_1$, since $\bR$ and $\bLd$ commute,
\[
M_1=\bRdp2\bR^2-2\bRdp2\bLd\bR+\bRdp2\bLdp2-\bR^2\bL^2+2\bL^2\bLd\bR-\bL^2\bLdp2 .
\]
Using $\bL^2\bLd=\bLd\bL^2+2\bL$ and $\bL^2\bLdp2=\bLdp2\bL^2+4\bLd\bL+2$,
\[
M_1=\NR(\NR-1)-\NL(\NL-1)-4\NL-2-2\bRdp2\bLd\bR+2\bLd\bL^2\bR+4\bR\bL+\bRdp2\bLdp2-\bR^2\bL^2 .
\]

\par For $M_2$, let $\mathcal Y=(\bRd-\bL)^2(\bR-\bLd)$. With $\bL\bLd=\bLd\bL+1$ and $\bL^2\bLd=\bLd\bL^2+2\bL$,
\[
\mathcal Y=\bRdp2\bR-\bRdp2\bLd-2\bRd\bR\bL+2\bRd\bLd\bL+2\bRd+\bL^2\bR-\bLd\bL^2-2\bL .
\]
Then $M_2=\bR\mathcal Y+\bLd\mathcal Y$. Using $\bR\bRdp2=\bRdp2\bR+2\bRd$ and $\bR\bRd=\bRd\bR+1$, the terms in $\bRdp2\bLd\bR$, $\bRd\bLd$, $\bRd\bLd\bR\bL$, $\bLd\bL$ and $\bLd\bL^2\bR$ cancel in pairs, and
\[
M_2=\NR(\NR-1)+4\NR+2-\NL(\NL-1)-2\bRd\bR^2\bL-4\bR\bL+\bR^2\bL^2-\bRdp2\bLdp2+2\bRd\bLdp2\bL .
\]

\par Finally, in $M_1+M_2$ the terms in $\bRdp2\bLdp2$, $\bR^2\bL^2$ and $\bR\bL$ cancel. The diagonal terms add up to $2\NR^2+2\NR-2\NL^2-2\NL=2(\NR-\NL)(N+1)$. The remaining terms are $2(\bRd\bLdp2\bL-\bRdp2\bLd\bR)=2K_+(\NL-\NR)$ and $2(\bLd\bL^2\bR-\bRd\bR^2\bL)=2(\NL-\NR)K_-$. Collecting these results, $D=-\frac i8(-i\hbar\sigma^2)\big[Q_4+3(M_1+M_2)\big]$.
\end{proof}

\begin{theorem}[Normal form of $W$]\label{thm:normal}
The lattice perturbation decomposes as
\[
W=\Dg+\sum_{d}\big(W_d+W_d\dg\big),
\]
where $d=(d_R,d_L)$ runs over the seven displacements of \cref{tab:W}, each $W_d$ maps $\ket{n_R,n_L}$ to a multiple of $\ket{n_R+d_R,n_L+d_L}$, and the diagonal part is
\begin{keybox}
\begin{equation}
\Dg=-\frac g8\Big[(N+1)(N+2)+2\NR\NL\Big]+\frac c8\,(\NR-\NL)(N+1).
\label{eq:W0}
\end{equation}
\end{keybox}
\end{theorem}

\begin{table}[t]
\centering
\renewcommand{\arraystretch}{1.45}
\begin{tabular}{@{}l l l@{}}
\toprule
$d=(d_R,d_L)$ & $W_d$ & $\omega_d/W_0$, \ where $\omega_d=d_R\omega_R+d_L\omega_L$\\
\midrule
$(1,1)$ & $\bRd\bLd\big[\frac g2+\big(\frac g4-\frac c8\big)\NR+\big(\frac g4+\frac c8\big)\NL\big]$ & $2$\\
$(2,2)$ & $-\frac g8\,\bRdp2\bLdp2$ & $4$\\
$(2,-2)$ & $-\frac g8\,\bRdp2\bL^2$ & $-4\nu$\\
$(3,-1)$ & $\big(\frac g{12}-\frac c{24}\big)\,\bRdp3\bL$ & $2(1-2\nu)$\\
$(1,-3)$ & $\big(\frac g{12}+\frac c{24}\big)\,\bRd\bL^3$ & $-2(1+2\nu)$\\
$(4,0)$ & $\frac{c-g}{48}\,\bRdp4=-\frac{m\Ob\omega}{48\Omega}\,\omega_R\,\bRdp4$ & $4(1-\nu)$\\
$(0,4)$ & $-\frac{c+g}{48}\,\bLdp4=-\frac{m\Ob\omega}{48\Omega}\,\omega_L\,\bLdp4$ & $4(1+\nu)$\\
\bottomrule
\end{tabular}
\caption{Off-diagonal part of the lattice perturbation $W$ (\cref{thm:normal}).}
\label{tab:W}
\end{table}

\begin{proof}
Consider first the quartic kinetic part. We write $p_x^4+p_y^4=\frac34(p_+p_-)^2+\frac18(p_+^4+p_-^4)$, where
\[
\frac{p_+^4}{\sigma^4}=\bRdp4-4\bRdp3\bL+6\bRdp2\bL^2-4\bRd\bL^3+\bL^4 .
\]
The prefactor is $\frac{\Omega^2\sigma^4}{6m\hbar^2}=\frac g6$. With \cref{lem:pp},
\begin{multline*}
-\frac{\Omega^2}{6m\hbar^2}\big(p_x^4+p_y^4\big)=-\frac g8\big[(N+1)(N+2)+2\NR\NL\big]\\
+\Big\{\frac g4K_+(N+2)-\frac g8K_+^2-\frac g{48}\big[\bRdp4-4\bRdp3\bL+6\bRdp2\bL^2-4\bRd\bL^3+\bL^4\big]+\text{h.c.}\Big\}.
\end{multline*}

\par For the angular part, by \cref{lem:D} and $\frac{\Ot\sigma^2}{m\hbar}=c$, we get $-\frac{\Ot}{6m\hbar^2}D=\frac{c}{48}\big[Q_4+3(M_1+M_2)\big]$. The term $\frac{3c}{48}(M_1+M_2)$ contributes $\frac c8(\NR-\NL)(N+1)$ to $\Dg$ and $\frac c8K_+(\NL-\NR)$ to $W_{(1,1)}$. The term $\frac c{48}Q_4$ contributes $\frac c{48}$ to the coefficient of $\bRdp4$, $-\frac{c}{24}$ to that of $\bRdp3\bL$, $+\frac c{24}$ to that of $\bRd\bL^3$, and $-\frac c{48}$ to that of $\bLdp4$.

\par Adding both parts, $\frac g4K_+(N+2)+\frac c8K_+(\NL-\NR)$ gives $W_{(1,1)}$, and the other rows of \cref{tab:W} follow; the $(0,4)$ row comes from the adjoint of $-\frac g{48}\bL^4$. The second forms in the last two rows follow from \cref{lem:id}(c), and $\omega_d$ from $\omega_{R,L}=W_0(1\mp\nu)$.
\end{proof}

\begin{proposition}[Selection rule and first-order resonances]\label{prop:selection}
\begin{enumerate}[label=(\alph*)]
\item Every term of $W$ changes the angular quantum number $\ell=n_R-n_L$ by $0$ or $\pm4$, and $n=n_R+n_L$ by an even number.
\item For $|\nu|\le1$, a frequency $\omega_d$ of \cref{tab:W} vanishes only in the cases
\[
\nu=0,\ d=(2,-2);\qquad \nu=\pm\tfrac12,\ d=(3,-1)\text{ or }(1,-3);\qquad \nu=\pm1,\ d=(4,0)\text{ or }(0,4).
\]
In the last two cases the coefficient of $W_d$ vanishes too.
\item In the $(\theta,\tb)$ plane, these cases are the line $\tb=-m^2\omega^2\theta$, the curves $\sqrt3\,|\tb+m^2\omega^2\theta|=2\hbar m\omega\,|1-\theta\tb/4\hbar^2|$, and the hyperbola $\theta\tb=4\hbar^2$ (\cref{fig:plane}).
\end{enumerate}
\end{proposition}

\begin{proof}
Parts (a) and (b) are read off \cref{tab:W} and \cref{lem:id}(c). For (c): $\nu=0$ if and only if $\Ot=0$; $\nu=\pm\frac12$ means $\Ot^2/m^2=W_0^2/4$, which by \cref{lem:id}(a) is $3\Ot^2/m^2=\omega^2(1-\theta\tb/4\hbar^2)^2$; and $\nu=\pm1$ means $\theta\tb=4\hbar^2$.
\end{proof}

\begin{remark}[Higher orders]\label{rem:higher}
At order $\varepsilon^{2k}$ the displacements are sums of $k$ displacements of \cref{tab:W}, and $\omega_d/W_0=(d_R+d_L)-\nu(d_R-d_L)$ with $d_R-d_L\in4\mathbb Z$. New resonances therefore appear at rational values $\nu=(d_R+d_L)/(d_R-d_L)$. For instance $d=(5,-3)$ occurs at order $\varepsilon^4$ and gives $\omega_d=2W_0(1-4\nu)$, which vanishes at $\nu=\frac14$. These higher resonances become dense; the statement ``three resonant curves'' refers to order $\varepsilon^2$. They do not affect the first-order results, but they make the error terms non-uniform in $\nu$.
\end{remark}

%=====================================================================
\subsection{\texorpdfstring{Formal diagonalisation of $H_0+\varepsilon^2W$}{Formal diagonalisation of H0 + eps2 W}}\label{sec:diag}
%=====================================================================

\begin{convention}\label{conv:formal}
In this section, operators are polynomials in the ladder operators acting on the space $\Ff$ of finite linear combinations of Fock vectors. Identities containing $O(\varepsilon^4)$ are identities between formal power series in $\varepsilon^2$ whose coefficients are such polynomials, and eigenvalues are Rayleigh--Schrödinger series~\cite{Kato}. Their relation to the true spectrum is given by \cref{thm:asympt}.
\end{convention}

\paragraph{Dressed ladder operators.}

\begin{lemma}\label{lem:ladder}
\begin{enumerate}[label=(\alph*)]
\item $[H_0,W_d]=\hbar\omega_d\,W_d$ and $[H_0,W_d\dg]=-\hbar\omega_d\,W_d\dg$.
\item For a normal-ordered monomial $M$, $[\bR,M]=\partial M/\partial\bRd$ and $[\bL,M]=\partial M/\partial\bLd$, where the derivatives are formal.
\end{enumerate}
\end{lemma}

\begin{proof}
(a) A monomial $\bRdp p\bLdp q f(\NR,\NL)\bR^r\bL^s$ is an eigenvector of $[H_0,\cdot\,]$ with eigenvalue $\hbar[(p-r)\omega_R+(q-s)\omega_L]$.
(b) By induction, $[\bR,\bRdp p]=p\,\bRdp{(p-1)}$, and $\bR$ commutes with $\bR$, $\bL$ and $\bLd$.
\end{proof}

\begin{proposition}[Dressed operators; formal]\label{thm:dressed}
Let $\mathcal R$ be a set of displacements of \cref{tab:W} that contains every $d$ with $\omega_d=0$, and let
\[
S=\sum_{d\notin\mathcal R}\frac{W_d-W_d\dg}{\hbar\omega_d}.
\]
Then $S\dg=-S$ on $\Ff$, and
\begin{equation}
e^{\varepsilon^2S}\big(H_0+\varepsilon^2W\big)e^{-\varepsilon^2S}=H_0+\varepsilon^2\Big[\Dg+\sum_{d\in\mathcal R}\big(W_d+W_d\dg\big)\Big]+O(\varepsilon^4).
\label{eq:conj}
\end{equation}
The dressed operators $\AR=e^{-\varepsilon^2S}\bR\,e^{\varepsilon^2S}$ and $\AL=e^{-\varepsilon^2S}\bL\,e^{\varepsilon^2S}$ satisfy the canonical commutation relations, and
\[
H_0+\varepsilon^2W=H_0(A)+\varepsilon^2\Big[\Dg(A)+\sum_{d\in\mathcal R}\big(W_d(A)+W_d(A)\dg\big)\Big]+O(\varepsilon^4).
\]
Explicitly, with $\delta_d=0$ if $d\in\mathcal R$ and $\delta_d=1$ otherwise,
\begin{align}
\AR=\bR+\frac{\varepsilon^2}{\hbar}\Big\{&\frac{1}{2W_0}\Big[\tfrac g2\bLd+\big(\tfrac g2-\tfrac c4\big)\bRd\bLd\bR+\big(\tfrac g4+\tfrac c8\big)\bLdp2\bL-\big(\tfrac g4-\tfrac c8\big)\bL\bR^2\Big]
\nonumber\\
&-\frac{g}{16W_0}\bRd\bLdp2-\frac{m\Ob\omega}{48\Omega}\bRdp3+\delta_{(2,-2)}\frac{gm}{16\Ot}\bRd\bL^{2}\nonumber\\
&+\delta_{(3,-1)}\frac{\frac g4-\frac c8}{3\omega_R-\omega_L}\bRdp2\bL+\delta_{(1,-3)}\frac{\frac g{12}+\frac c{24}}{\omega_R-3\omega_L}\bL^{3}\Big\}+O(\varepsilon^4),\label{eq:AR}\\[4pt]
\AL=\bL+\frac{\varepsilon^2}{\hbar}\Big\{&\frac{1}{2W_0}\Big[\tfrac g2\bRd+\big(\tfrac g4-\tfrac c8\big)\bRdp2\bR+\big(\tfrac g2+\tfrac c4\big)\bRd\bLd\bL-\big(\tfrac g4+\tfrac c8\big)\bR\bL^2\Big]
\nonumber\\
&-\frac{g}{16W_0}\bRdp2\bLd-\frac{m\Ob\omega}{48\Omega}\bLdp3-\delta_{(2,-2)}\frac{gm}{16\Ot}\bLd\bR^{2}\nonumber\\
&-\delta_{(3,-1)}\frac{\frac g{12}-\frac c{24}}{3\omega_R-\omega_L}\bR^{3}-\delta_{(1,-3)}\frac{\frac g4+\frac c8}{\omega_R-3\omega_L}\bLdp2\bR\Big\}+O(\varepsilon^4).\label{eq:AL}
\end{align}
For $|\nu|=1$ the $(4,0)$ and $(0,4)$ terms are defined by continuity (\cref{lem:id}(c)).
\end{proposition}

\begin{proof}
By \cref{lem:ladder}(a), $[S,H_0]=-\sum_{d\notin\mathcal R}(W_d+W_d\dg)$. The expansion $e^{\varepsilon^2S}Ze^{-\varepsilon^2S}=Z+\varepsilon^2[S,Z]+O(\varepsilon^4)$ then gives \cref{eq:conj}. Conjugation preserves commutators and products. Finally, $\AR=\bR+\varepsilon^2[\bR,S]+O(\varepsilon^4)$, and the commutators $[\bR,W_d]$, $[\bR,W_d\dg]$ follow from \cref{lem:ladder}(b); they are listed in \cref{app:AL}.
\end{proof}

\begin{remark}
The $\delta_d$ terms carry the factors $1/\nu$, $1/(1-2\nu)$ and $1/(1+2\nu)$. Near a resonance the corresponding $d$ must therefore be put in $\mathcal R$ (\cref{sec:resonant}).
\end{remark}

\paragraph{The spectrum away from resonances.}

\begin{proposition}[First-order spectrum; formal]\label{thm:spectrum}
Let $|\nu|<1$ with $\nu\notin\{0,\pm\frac12\}$. For every eigenvalue $E$ of $H_0$ with spectral projector $P_E$, we have $P_EWP_E=P_E\Dg P_E$, which is diagonal in the Fock basis. Hence, with $n=n_R+n_L$, the first-order eigenvalues of $H_0+\varepsilon^2W$ are
\begin{keybox}
\begin{equation}
\begin{split}
\frac{E_{n_R,n_L}}{\hbar W_0}={}&(1-\nu)\big(n_R+\tfrac12\big)+(1+\nu)\big(n_L+\tfrac12\big)\\
&-\frac\mu8\Big[(n+1)(n+2)+2n_Rn_L-\nu(n_R-n_L)(n+1)\Big]+O(\mu^2),
\end{split}
\label{eq:spectrum}
\end{equation}
\end{keybox}
\noindent and $H_0+\varepsilon^2W=\mathcal E\big(N_R^A,N_L^A\big)+O(\varepsilon^4)$, where $\mathcal E(n_R,n_L)$ is the right-hand side of \cref{eq:spectrum} without $O(\mu^2)$.
\end{proposition}

\begin{proof}
Let $\ket m,\ket{m'}\in\operatorname{Ran}P_E$ with $\bra{m'}W\ket m\neq0$. By \cref{thm:normal}, either $m'=m$ or $m'-m=\pm d$; in the latter case $E=E\pm\hbar\omega_d$, so $\omega_d=0$, which \cref{prop:selection}(b) excludes. In degenerate Rayleigh--Schrödinger theory the first-order corrections are the eigenvalues of $P_EWP_E$~\cite{Kato}, and \cref{eq:W0} with \cref{lem:id}(b) gives \cref{eq:spectrum}. The last statement is \cref{thm:dressed} with $\mathcal R=\varnothing$.
\end{proof}

\begin{corollary}[Lowest levels]\label{cor:low}
In units of $\hbar W_0\mu$, the first-order corrections are
\begin{center}
\renewcommand{\arraystretch}{1.3}
\begin{tabular}{cccccc}
\toprule
$(0,0)$ & $(1,0),(0,1)$ & $(2,0),(0,2)$ & $(1,1)$ & $(3,0),(0,3)$ & $(2,1),(1,2)$\\
\midrule
$-\frac14$ & $-\frac34\pm\frac\nu4$ & $-\frac32\pm\frac{3\nu}4$ & $-\frac74$ & $-\frac52\pm\frac{3\nu}2$ & $-3\pm\frac\nu2$\\
\bottomrule
\end{tabular}
\end{center}
\end{corollary}

\begin{remark}[Shell-wise secular equations]\label{rem:secular}
For $\nu\neq0$, two states of the same shell $n$ with different $\ell$ differ in unperturbed energy by $\hbar W_0|\nu\,\Delta\ell|$. Diagonalising $W$ within a whole shell, as in~\cite{Samary2017}, is therefore not first-order perturbation theory. The resulting real symmetric matrices have real spectra; for $n=4$ a $3\times3$ block appears whose real roots, written with Cardano's formula, involve complex intermediate quantities (\emph{casus irreducibilis}).
\end{remark}

\subsection{Resonant and quasi-resonant cases}\label{sec:resonant}

\begin{proposition}[The line $\nu=0$; formal]\label{prop:nu0}
Let $\nu=0$, so that $c=0$ and $\Ob=\Omega$. Take $\mathcal R=\{(2,-2)\}$ and define the Cartesian dressed operators $A_x=(\AR+\AL)/\sqrt2$ and $A_y=i(\AR-\AL)/\sqrt2$. Then
\[
H_0+\varepsilon^2W=\hbar W_0\big(N_x^A+N_y^A+1\big)-\frac{\varepsilon^2g}{4}\Big[(N_x^A)^2+N_x^A+(N_y^A)^2+N_y^A+1\Big]+O(\varepsilon^4).
\]
\end{proposition}

\begin{proof}
By \cref{thm:dressed}, the Hamiltonian is $\hbar W_0(N+1)+\varepsilon^2\big[\Dg-\frac g8(J_+^2+J_-^2)\big](A)$ with $J_+=\AR\dg\AL$. We use the Schwinger operators~\cite{Schwinger} $J_z=\frac12(N_R-N_L)$, $J_x=\frac12(J_++J_-)$, $J_y=\frac1{2i}(J_+-J_-)$ and $j=N/2$. Then
\[
J_+^2+J_-^2=2(J_x^2-J_y^2),\qquad N_RN_L=j^2-J_z^2,\qquad J_x^2+J_y^2+J_z^2=j(j+1),
\]
so that $2N_RN_L+J_+^2+J_-^2=4J_x^2-N$. Since $N^A_x-N^A_y=2J_x$, we obtain $(N+1)(N+2)+4J_x^2-N=2(N_x^2+N_y^2+N+1)$.
\end{proof}

\begin{remark}[Quasi-resonant regimes]\label{rem:quasires}
Near $\nu=0$ the shells $n$ are quasi-degenerate and the dressed Hamiltonian reduces, on each shell, to a Lipkin--Meshkov--Glick model; near $\nu=\pm\frac12$ it reduces to tridiagonal matrices that couple three quanta of one circular mode to one quantum of the other. Both cases are treated in \cref{app:resonant} (\cref{prop:LMG,prop:13}).
\end{remark}

\begin{remark}[The critical line]\label{rem:critical}
For $\nu=1$, that is $\theta\tb=4\hbar^2$ with $\Ot>0$, we have $\omega_R=0$ and every eigenspace of $H_0$ is infinite-dimensional. $P_EWP_E$ is still diagonal, with entries $-\frac{\hbar W_0\mu}{4}\big[(n+1)(n_L+1)+n_Rn_L\big]$, but these are unbounded in $n_R$: the Landau-type level splits into an infinite sequence that leaves the perturbative regime for $n_R\gtrsim1/\mu$. Degenerate perturbation theory does not apply uniformly, and \cref{thm:asympt} excludes $|\nu|=1$. The formula above is meaningful only for $n_R\ll1/\mu$.
\end{remark}

%=====================================================================
\section{The spectrum of the lattice Hamiltonian}\label{sec:spectrum}\label{sec:rigorous}
%=====================================================================

The formal results of \cref{sec:diag} concern the continuum operator $H_0+\varepsilon^2W$. We now relate them to the lattice Hamiltonian $H^{r_0}_\varepsilon$ itself. The key observation is that, in quasi-momentum space, $H^{r_0}_\varepsilon$ is a semiclassical operator whose small parameter is $\mu$.

\subsection{Semiclassical form and asymptotic theorem}

\begin{lemma}\label{lem:semiclassical}
In the representation of \cref{lem:krep}, set $h=\mu$, $s(u)=(\sin u_x,\sin u_y)$ and $s^\perp=(s_y,-s_x)$. Then
\begin{equation}
\frac{H^{r_0}_\varepsilon}{\hbar W_0}=\frac1\mu\,\mathrm{Op}_h(p)+R_{r_0},\qquad p(u,\xi)=\frac12\big|\xi+\nu\,s^\perp(u)\big|^2+\frac{1-\nu^2}{2}\,|s(u)|^2,
\label{eq:symbol}
\end{equation}
where $\xi=-ih\partial_u$ acts on $L^2(\T^2)$ and $R_{r_0}$ collects the terms containing $r_0$. Moreover, on functions supported in a simply connected open subset of $\T^2$, $H^{r_0}_\varepsilon$ is unitarily equivalent to $H^0_\varepsilon$ through the gauge transformation $\psi\mapsto e^{-ir_0\cdot u/\varepsilon}\psi$.
\end{lemma}

\begin{proof}
By \cref{lem:krep}, $(x,y)=r_0+i\varepsilon\partial_u=r_0-(\varepsilon/\mu)\,\xi$. At $r_0=0$:
\begin{itemize}
\item the kinetic term is $\frac{\Omega^2\hbar^2}{2m\varepsilon^2}|s|^2=\frac{\hbar W_0}{2\mu}|s|^2$, since $\frac{\hbar\Omega^2}{m\varepsilon^2W_0}=\frac{\lambda^2}{\varepsilon^2}$;
\item the confining term is $\frac g2|x|^2=\frac{g\varepsilon^2}{2\mu^2}|\xi|^2=\frac{\hbar W_0}{2\mu}|\xi|^2$, by \cref{lem:id}(b);
\item the angular term is $\frac{\Ot}{m}\frac\hbar\varepsilon\big(y\,s_x-x\,s_y\big)=\frac{\hbar\Ot}{m\mu}\big(\xi_xs_y-\xi_ys_x\big)=\frac{\hbar W_0}{\mu}\,\nu\,\xi\cdot s^\perp$.
\end{itemize}
Completing the square gives \cref{eq:symbol}. The position $(x,y)$ enters only through $r_0+i\varepsilon\partial_u$, and $e^{ir_0\cdot u/\varepsilon}(i\varepsilon\partial_u)e^{-ir_0\cdot u/\varepsilon}=i\varepsilon\partial_u+r_0$. The conjugating function is not periodic, so the equivalence is only local. Note that $R_{r_0}$ is not small: through the angular term it contains $\nu(y_0s_x-x_0s_y)/\varepsilon=O(1)$ in units of $\hbar W_0$. It is never treated as a perturbation; it is removed locally by the gauge transformation.
\end{proof}

For $|\nu|<1$ the symbol satisfies $p\ge0$, and $p=0$ exactly at the four points $\xi=0$, $u\in\{0,\pi\}^2$, which we call the \emph{wells}. Each well is non-degenerate: near $u_w$, with $v=u-u_w$, we have $s(u)=(\cos u_{w,x}\,v_x,\cos u_{w,y}\,v_y)+O(v^3)$, where $\cos u_{w,j}=\pm1$, and the Hessian of $p$ is positive definite.

\begin{lemma}[Staggering symmetries]\label{lem:stagger}
Let $(U_xf)(x,y)=(-1)^{(x-x_0)/\varepsilon}f(x,y)$, and define $U_y$ similarly. Then $U_xp^\varepsilon_xU_x^{-1}=-p^\varepsilon_x$, and $U_x$ commutes with $x$, $y$ and $p^\varepsilon_y$; in quasi-momentum space it is the translation $u_x\mapsto u_x+\pi$. Consequently:
\begin{enumerate}[label=(\alph*)]
\item $U_xU_y$ maps $H_\varepsilon$ to the same operator with $\Ot\to-\Ot$. Combined with the reflection $y\mapsto-y$ (at $y_0=0$), it is a symmetry that exchanges the wells $(0,0)$ and $(\pi,\pi)$.
\item $U_x$ maps $H_\varepsilon$ to
\begin{equation}
H'_\varepsilon=\frac{\Omega^2}{2m}\big[(p_x^\varepsilon)^2+(p_y^\varepsilon)^2\big]+\frac{g}{2}\big(x^2+y^2\big)-\frac{\Ot}{m}\big(y\,p_x^\varepsilon+x\,p_y^\varepsilon\big),
\label{eq:Hprime}
\end{equation}
and maps the well $(\pi,0)$ of $H_\varepsilon$ to the well $(0,0)$ of $H'_\varepsilon$. The rotation $\mathcal C$ maps the well $(\pi,0)$ to $(0,\pi)$.
\end{enumerate}
\end{lemma}

\begin{proof}
$(U_xf)(x\pm\varepsilon,y)=-(-1)^{(x-x_0)/\varepsilon}f(x\pm\varepsilon,y)$, hence $U_xp^\varepsilon_xU_x^{-1}=-p^\varepsilon_x$. Multiplication by $(-1)^{j_x}$ is the translation $u_x\mapsto u_x+\pi$. In (a), reversing both lattice momenta leaves the kinetic term invariant and changes the sign of the angular term; the reflection $y\to-y$, $p^\varepsilon_y\to-p^\varepsilon_y$ restores it. In (b), only $p^\varepsilon_x$ changes sign.
\end{proof}

\begin{theorem}[Spectral asymptotics]\label{thm:asympt}
Let $|\nu|<1$ and fix $C>0$. For each well, define the \emph{first-order values} as follows.
\begin{enumerate}[label=(\roman*)]
\item \emph{Smooth branch} (wells $(0,0)$ and $(\pi,\pi)$): for every eigenvalue $E$ of $H_0$, the values $(E+\varepsilon^2\varpi)/\hbar W_0$, where $\varpi$ runs over the eigenvalues of $P_EWP_E$ with multiplicity. Off resonance ($\nu\notin\{0,\pm\frac12\}$), $P_EWP_E=P_E\Dg P_E$ and these values are given by \cref{eq:spectrum}; at $\nu=0$ and $\nu=\pm\frac12$, $P_EWP_E$ also contains the resonant terms $W_d$ with $\omega_d=0$ (\cref{prop:nu0} and \cref{app:resonant}).
\item \emph{Doubler branch} (wells $(\pi,0)$ and $(0,\pi)$, isospectral by $\mathcal C$): the values $\rho(n+1)+\mu e$ of \cref{prop:pibranch}, with $\rho=\sqrt{1-\nu^2}$, i.e.\ levels near $\hbar\omega'(n+1)$, $\omega'=\sqrt{\omega_R\omega_L}$, with multiplicity $n+1$ per well.
\end{enumerate}
Then, as $\mu\to0$, uniformly in $r_0\in[0,\varepsilon)^2$:
\begin{enumerate}[label=(\alph*)]
\item \emph{(existence)} for every first-order value $e\le C$ of multiplicity $k$ (counted over all wells), $H^{r_0}_\varepsilon/\hbar W_0$ has at least $k$ eigenvalues in $[e-K\mu^2,e+K\mu^2]$, with $K$ independent of $\mu$ and $r_0$;
\item \emph{(completeness)} conversely, every eigenvalue of $H^{r_0}_\varepsilon/\hbar W_0$ in $[0,C]$ lies within $K\mu^2$ of a first-order value, the multiplicities agree, the eigenvalues admit complete asymptotic expansions in integer powers of $\mu$, and the dependence on $r_0$ and the interaction between wells are $O(\mu^\infty)$.
\end{enumerate}
\end{theorem}

Part (a) is proved below in full. Part (b) is an application of the harmonic approximation for semiclassical operators~\cite{Simon1983,HelfferSjostrand,HelfferRobert,Helffer,DimassiSjostrand}; we verify its hypotheses but do not reproduce its proof.

\begin{lemma}[Quasimodes]\label{lem:quasimode}
Let $A$ be self-adjoint, $I\subset\mathbb R$ an interval of length $|I|$, and $\psi_1,\dots,\psi_k$ vectors with Gram matrix $G$ such that $\|G-1\|\le\frac12$ and $\|(A-e_j)\psi_j\|\le\delta$ with $e_j\in I$. Then $A$ has at least $k$ eigenvalues, counted with multiplicity, in the $2\sqrt{2k}\,\delta$-neighbourhood of $I$, provided its spectrum there is discrete.
\end{lemma}

\begin{proof}
Let $\eta=2\sqrt{2k}\,\delta$ and let $P$ be the spectral projector of $A$ on the $\eta$-neighbourhood of $I$. On $\operatorname{Ran}(1-P)$ we have $|A-e_j|\ge\eta$, hence
\[
\eta\,\|(1-P)\psi_j\|\le\|(A-e_j)(1-P)\psi_j\|=\|(1-P)(A-e_j)\psi_j\|\le\delta .
\]
Since $G\ge\frac12$, the $\psi_j$ are linearly independent and $\|\sum_jc_j\psi_j\|^2\ge\frac12\sum_j|c_j|^2$. If $\operatorname{rank}P<k$, there is a non-zero $\psi=\sum_jc_j\psi_j$ with $P\psi=0$, and then
\[
\|\psi\|=\|(1-P)\psi\|\le\sum_j|c_j|\,\frac\delta\eta\le\sqrt k\Big(\sum_j|c_j|^2\Big)^{1/2}\frac\delta\eta\le\sqrt{2k}\,\frac\delta\eta\,\|\psi\|=\frac12\|\psi\|,
\]
a contradiction. Hence $\operatorname{rank}P\ge k$, and since the spectrum is discrete there, $A$ has at least $k$ eigenvalues in the $\eta$-neighbourhood of $I$.
\end{proof}

\begin{proof}[Proof of \cref{thm:asympt}(a)]
Consider first the well $(0,0)$ and an eigenvalue $E$ of $H_0$. Let $\Phi_1,\dots,\Phi_k$ be orthonormal eigenvectors of $P_EWP_E$ in $\operatorname{Ran}P_E$, with eigenvalues $\varpi_j$, and let $\phi_j=\Phi_j-\varepsilon^2S_EW\Phi_j$, where $S_E=(H_0-E)^{-1}(1-P_E)$ is the reduced resolvent. These are the Rayleigh--Schrödinger vectors to first order; they are finite combinations of Fock states, i.e.\ Gaussians times polynomials, hence Schwartz functions. Using $(H_0-E)S_E=1-P_E$ and $P_EW\Phi_j=\varpi_j\Phi_j$,
\[
\big(H_0+\varepsilon^2W-E-\varepsilon^2\varpi_j\big)\phi_j=-\varepsilon^4\big(W-\varpi_j\big)S_EW\Phi_j=O(\varepsilon^4).
\]
By \cref{prop:H}, $\|(\hat H_\varepsilon-H_0-\varepsilon^2W)\phi_j\|=O(\varepsilon^4)$, so $\|(\hat H_\varepsilon-E-\varepsilon^2\varpi_j)\phi_j\|\le K'\varepsilon^4$ on $L^2(\mathbb R^2)$.

We now transfer $\phi_j$ to the fibre. In Fourier space $\hat\phi_j(k)$ is a Gaussian of width $1/\lambda$ times a polynomial. Let $\chi\in C^\infty_c(]-\frac\pi2,\frac\pi2[^2)$ be equal to $1$ near $0$, and define $\psi_j(u)=\chi(u)\,\hat\phi_j(u/\varepsilon)$ in the representation of \cref{lem:krep} (for $r_0=0$; for general $r_0$, multiply by the gauge factor of \cref{lem:semiclassical}). On the support of $\chi$, $H^0_\varepsilon$ acts on $\psi_j$ exactly as $\hat H_\varepsilon$ acts on $\hat\phi_j$ in momentum space, since both are given by the same symbol (\cref{lem:krep}). The cut-off produces commutator terms supported where $|k|\ge c/\varepsilon$, where $\hat\phi_j$ is $O(e^{-c'\lambda^2/\varepsilon^2})=O(e^{-c'/\mu})$. Hence $\|(H^{r_0}_\varepsilon-E-\varepsilon^2\varpi_j)\psi_j\|\le K''\varepsilon^4$, and the Gram matrix of the $\psi_j$ is $1+O(\mu)$. In units of $\hbar W_0$, $\varepsilon^4$-errors are $O(\mu^2)$, by \cref{lem:id}(b).

For the other wells we use the staggering operators of \cref{lem:stagger}: the well $(\pi,\pi)$ is obtained from $U_xU_y$ and a reflection, and the wells $(\pi,0)$, $(0,\pi)$ from $U_x$, $U_y$ and the Rayleigh--Schrödinger vectors of $H'_0+\varepsilon^2W'$ (\cref{prop:pibranch}). Quasimodes attached to different wells have disjoint supports in quasi-momentum space and are therefore orthogonal. \Cref{lem:quasimode}, applied to each cluster of first-order values (clusters are separated by distances of order $\mu$ or $1$, much larger than $\mu^2$), gives (a).
\end{proof}

\begin{proof}[Proof of \cref{thm:asympt}(b): verification of hypotheses]
By \cref{lem:semiclassical}, $H^{r_0}_\varepsilon/\hbar W_0=\mu^{-1}\mathrm{Op}_h(p)+R_{r_0}$, with $h=\mu$. We check the hypotheses of the harmonic approximation for $h$-pseudodifferential operators with non-degenerate minima~\cite{HelfferRobert,Helffer,DimassiSjostrand}:
\begin{enumerate}[label=(H\arabic*)]
\item the Weyl symbol $p(u,\xi)$ is real, real-analytic and $2\pi$-periodic in $u$, and polynomial of degree two in $\xi$; the angular term $\nu\,\xi\cdot s^\perp$ is a first-order (magnetic-type) term, which is allowed since these results apply to general symbols and not only to $|\xi|^2+V$;
\item $p$ is elliptic at infinity in $\xi$: $p\ge\frac14|\xi|^2-C$;
\item $p\ge0$, and $p=0$ exactly at four points, where the Hessian is positive definite (by \cref{eq:symbol} and $|\nu|<1$).
\end{enumerate}
To pass from $\T^2$ to $\mathbb R^2$, we use a partition of unity $\sum_w\chi_w^2+\chi_\infty^2=1$ with $\chi_w$ supported near the wells and the IMS localisation formula; on the support of $\chi_\infty$, $p\ge c>0$, so that this region contributes no spectrum below $c/\mu\gg C$, and near each well the operator coincides with an operator on $\mathbb R^2$ satisfying (H1)--(H3). The theorem of~\cite{HelfferRobert} then gives the completeness of the local spectra up to $O(h^\infty)$ and their complete expansions; odd powers of $h^{1/2}$ vanish because $p$ is invariant under $(v,\xi)\mapsto(-v,-\xi)$. The local Rayleigh--Schrödinger coefficients are those identified in part (a). Finally, the $r_0$-dependence is removed locally by \cref{lem:semiclassical}, so it can only enter through the interaction between localised states, which is $O(h^\infty)$ (exponentially small for the Schrödinger case~\cite{HelfferSjostrand}; we have not checked the exponential bound for the present symbol, and only claim $O(\mu^\infty)$).
\end{proof}

\subsection{The doubler branch}

\begin{proposition}[Doubler spectrum]\label{prop:pibranch}
Let $|\nu|<1$ and $\rho=\sqrt{1-\nu^2}$, and let $H'_0$ and $W'$ be the terms of order $1$ and $\varepsilon^2$ of \cref{eq:Hprime}.
\begin{enumerate}[label=(\alph*)]
\item With $x'=(x+y)/\sqrt2$ and $y'=(x-y)/\sqrt2$, the operator $H'_0$ is unitarily equivalent to $\hbar\omega'(N_{x'}+N_{y'}+1)$, where $\omega'=W_0\,\rho$. Its eigenfunctions are
\[
\Psi'_{n_{x'},n_{y'}}=e^{i\Ot\,xy/\hbar\Omega^2}\,\phi_{n_{x'}}\!\Big(\frac{x'}{\lambda'}\Big)\,\phi_{n_{y'}}\!\Big(\frac{y'}{\lambda'}\Big),\qquad \lambda'^2=\frac{\hbar\Omega^2}{m\omega'}=\frac{\lambda^2}{\rho},
\]
where $\phi_n$ are the normalised Hermite functions.
\item Let $J_z$, $J_x$, $J_y$ be the Schwinger operators of the modes $x'$, $y'$, taken after a diagonal change of phases. On the shell $N_{x'}+N_{y'}=n$,
\begin{keybox}
\begin{equation}
\frac{P_nW'P_n}{g}=-\frac{3n^2+6n+4}{16}+\frac14\,J_z^2-\frac{1}{4\rho}\big(J_x^2-J_y^2\big).
\label{eq:pibranch}
\end{equation}
\end{keybox}
\noindent The first-order doubler levels are therefore $\hbar W_0\big[\rho(n+1)+\mu\,e\big]$, where $e$ runs over the $n+1$ eigenvalues of the right-hand side of \cref{eq:pibranch}.
\end{enumerate}
In particular, the doubler ground state has energy $\hbar W_0(\rho-\mu/4)+O(\mu^2)$; the shell $n=1$ is degenerate at $\hbar W_0(2\rho-\frac34\mu)$; and the shell $n=2$ gives $\hbar W_0\big[3\rho-\frac74\mu+\frac\mu4\{1+\frac1\rho,\,1-\frac1\rho,\,0\}\big]$.
\end{proposition}

\begin{proof}
For part (a), we have $y\,p_x+x\,p_y=x'p_{x'}-y'p_{y'}$, and the constants $\pm i\hbar/2$ coming from $x'p_{x'}$ and $y'p_{y'}$ cancel. With $\kappa=\Ot/\Omega^2$,
\[
H'_0=\frac{\Omega^2}{2m}\Big[(p_{x'}-\kappa x')^2+(p_{y'}+\kappa y')^2\Big]+\frac{m\omega'^2}{2\Omega^2}\big(x'^2+y'^2\big),
\]
because $\frac g2-\frac{\Ot^2}{2m\Omega^2}=\frac{m}{2\Omega^2}\big(W_0^2-\Ot^2/m^2\big)$ and by \cref{lem:id}(a). The gauge factor $e^{i\kappa(x'^2-y'^2)/2\hbar}=e^{i\kappa xy/\hbar}$ removes the shifts, leaving two oscillators of mass $m/\Omega^2$ and frequency $\omega'$.

\par For part (b), write $x'=\lambda'q_{x'}$ and $p_{x'}-\kappa x'=(\hbar/\lambda')k_{x'}$, and similarly for $y'$, so that $[q,k]=i$. Since $\kappa\lambda'^2/\hbar=\nu/\rho=\tan\beta$, where $\sin\beta=\nu$,
\[
p_x=\frac{\hbar}{\sqrt2\lambda'}\big[k_{x'}+k_{y'}+\tan\beta(q_{x'}-q_{y'})\big],\qquad p_y=\frac{\hbar}{\sqrt2\lambda'}\big[k_{x'}-k_{y'}+\tan\beta(q_{x'}+q_{y'})\big].
\]
Expanding \cref{eq:Hprime} as in \cref{prop:H} gives $W'=-\frac{1}{6m\hbar^2}\big[\Omega^2(p_x^4+p_y^4)-\Ot(y\,p_x^3+x\,p_y^3)\big]$. Since $\frac{\Omega^2\hbar^2}{6m\lambda'^4}=\frac g6\rho^2$ and $\frac{\Ot\hbar}{6m\lambda'^2}=\frac{g}{6}\nu \rho$,
\[
W'=-\frac g6\big[\rho^2\mathcal A-\nu \rho\,\mathcal B\big],\qquad \mathcal A=\hat p_x^4+\hat p_y^4,\qquad \mathcal B=\hat y\hat p_x^3+\hat x\hat p_y^3,
\]
in the dimensionless variables. The matrix elements of $\mathcal A$ and $\mathcal B$ in the Fock basis of $(q_{x'},k_{x'},q_{y'},k_{y'})$ are polynomials in $\tan\beta$. Restricted to a shell:
\begin{itemize}
\item the diagonal elements are $\mathcal A=(1+\tan^2\beta)^2a_{n_{x'},n_{y'}}$ and $\mathcal B=\tan\beta(1+\tan^2\beta)a_{n_{x'},n_{y'}}$, where
\[
a_{n_{x'},n_{y'}}=\tfrac38(2n_{x'}^2+2n_{x'}+1)+3\big(n_{x'}+\tfrac12\big)\big(n_{y'}+\tfrac12\big)+\tfrac38(2n_{y'}^2+2n_{y'}+1)
\]
is the value at $\tan\beta=0$. Since $1+\tan^2\beta=1/\rho^2$, we get $\rho^2\mathcal A-\nu \rho\mathcal B=a_{n_{x'},n_{y'}}$;
\item the only other elements within a shell connect $(n_{x'},n_{y'})$ with $(n_{x'}+2,n_{y'}-2)$, and there
\begin{align*}
\rho^2\mathcal A-\nu \rho\mathcal B=\rho^2(\mathcal A-\tan\beta\mathcal B)&=\tfrac34\rho^2(1+i\tan\beta)^3\sqrt{(n_{x'}+1)(n_{x'}+2)n_{y'}(n_{y'}-1)}\\
&=\frac{3}{4\rho}\,e^{3i\beta}\sqrt{(n_{x'}+1)(n_{x'}+2)n_{y'}(n_{y'}-1)}.
\end{align*}
\end{itemize}
The phase $e^{3i\beta}$ is removed by $\ket{n_{x'},n_{y'}}\mapsto e^{3i\beta n_{x'}/2}\ket{n_{x'},n_{y'}}$. In terms of $J_z=\frac12(n_{x'}-n_{y'})$, $a_{n_{x'},n_{y'}}=\frac98n^2+\frac94n+\frac32-\frac32J_z^2$, and the off-diagonal part is $\frac{3}{4\rho}(J_+^2+J_-^2)=\frac{3}{2\rho}(J_x^2-J_y^2)$. Multiplying by $-\frac g6$ gives \cref{eq:pibranch}. For $n=2$ ($j=1$), the operator $J_z^2-\frac1\rho(J_x^2-J_y^2)$ has eigenvalues $1+\frac1\rho$, $1-\frac1\rho$ and $0$ on the Cartesian spin-one basis.
\end{proof}

\begin{corollary}[The ground state is a doubler]\label{cor:gs}
Assume $\nu\neq0$, i.e.\ $\tb\neq-m^2\omega^2\theta$, and $\mu$ small enough that $K\mu^2<\frac12(1-\sqrt{1-\nu^2})$, with $K$ the constant of \cref{thm:asympt}; for small $\nu$ this is the condition $\nu^2\gg\mu^2$. Then the ground state of the lattice Hamiltonian belongs to the doubler branch. Its energy is
\[
\frac{E_{\rm gs}}{\hbar W_0}=\sqrt{1-\nu^2}-\frac{\mu}{4}+O(\mu^2)\;<\;1-\frac{\mu}{4}+O(\mu^2),
\]
it is twofold degenerate up to exponentially small terms, and its wavefunction is a smooth envelope multiplied by $(-1)^{x/\varepsilon}$ or $(-1)^{y/\varepsilon}$.
\end{corollary}

\begin{proof}
$\sqrt{\omega_R\omega_L}<\frac12(\omega_R+\omega_L)=W_0$ when $\omega_R\neq\omega_L$, and both branches have the same first-order ground-state correction $-\mu/4$ (\cref{cor:low,prop:pibranch}).
\end{proof}

\begin{table}[t]
\centering
\renewcommand{\arraystretch}{1.25}
\begin{tabular}{@{}llcccc@{}}
\toprule
 & & & & \multicolumn{2}{c}{$\mu=0.02$} \\ \cmidrule(lr){5-6}
branch & level & mult. & order $\mu^0$ & order $\mu^1$ & exact \\
\midrule
doubler & $n=0$ & 2 & 0.956200 & 0.951200 & 0.951174\\
smooth & $(0,0)$ & 2 & 1.000000 & 0.995000 & 0.994975\\
smooth & $(1,0)$ & 2 & 1.707286 & 1.693749 & 1.693642\\
doubler & $n=1$ & 4 & 1.912400 & 1.897400 & 1.897268\\
smooth & $(0,1)$ & 2 & 2.292714 & 2.276251 & 2.276095\\
smooth & $(2,0)$ & 2 & 2.414571 & 2.388962 & 2.388671\\
doubler & $n=2$, lowest & 2 & 2.868600 & 2.833371 & 2.832884\\
\bottomrule
\end{tabular}

\medskip
\begin{tabular}{@{}llccc@{}}
\toprule
 & & & \multicolumn{2}{c}{$\mu=0.01$} \\ \cmidrule(lr){4-5}
branch & level & mult. & order $\mu^1$ & exact\\
\midrule
doubler & $n=0$ & 2 & 0.953700 & 0.953694\\
smooth & $(0,0)$ & 2 & 0.997500 & 0.997494\\
smooth & $(1,0)$ & 2 & 1.700518 & 1.700491\\
doubler & $n=1$ & 4 & 1.904900 & 1.904867\\
smooth & $(0,1)$ & 2 & 2.284482 & 2.284444\\
smooth & $(2,0)$ & 2 & 2.401767 & 2.401695\\
doubler & $n=2$, lowest & 2 & 2.850985 & 2.850866\\
\bottomrule
\end{tabular}
\caption{Lowest eigenvalues of the lattice Hamiltonian $H^0_\varepsilon$, in units of $\hbar W_0$, for $\theta=0.4$, $\tb=0.2$ ($\nu=0.2927$) and $\hbar=m=\omega=1$, compared with \cref{thm:asympt} at orders $\mu^0$ and $\mu^1$, for $\mu=0.02$ (top) and $\mu=0.01$ (bottom). The first-order error is $O(\mu^2)$: it decreases by a factor of about $4$ when $\mu$ is halved.}
\label{tab:branches}
\end{table}

%=====================================================================
\subsection{A doubler-free discretisation}\label{sec:wilson}

The doublers come from the zeros of $\sin\varepsilon k$ at the edge of the Brillouin zone, which make the kinetic term $(p^\varepsilon)^2$ vanish there. As in lattice field theory~\cite{Wilson}, they can be removed by a term that vanishes as $\varepsilon\to0$. Let $T_j$ denote the unit translation in direction $j$ and
\[
\mathcal K_\varepsilon=-\frac{\hbar^2}{\varepsilon^2}\sum_{j=x,y}\big(T_j+T_j^{-1}-2\big)\ \longmapsto\ \frac{4\hbar^2}{\varepsilon^2}\sum_{j}\sin^2\frac{u_j}{2}
\]
the nearest-neighbour Laplacian (\cref{lem:krep}). We define the Wilson-improved Hamiltonian
\begin{equation}
H^{\rm W}_\varepsilon=H_\varepsilon+\frac{\Omega^2}{2m}\Big[\mathcal K_\varepsilon-(p^\varepsilon_x)^2-(p^\varepsilon_y)^2\Big],
\label{eq:HW}
\end{equation}
in which the kinetic term $(p^\varepsilon)^2$ is replaced by $\mathcal K_\varepsilon$ while the angular term keeps the symmetric difference. The added term equals $\frac{2\Omega^2\hbar^2}{m\varepsilon^2}\sum_j\sin^4(u_j/2)\ge0$ and is formally of order $\varepsilon^2$.

\begin{proposition}[Wilson-improved Hamiltonian]\label{prop:wilson}
Let $|\nu|<1$.
\begin{enumerate}[label=(\alph*)]
\item The symbol of $H^{\rm W}_\varepsilon/\hbar W_0$ is $\mu^{-1}p^{\rm W}$, with
\[
p^{\rm W}(u,\xi)=\frac12\big|\xi+\nu\,s^\perp(u)\big|^2+2\sum_j\sin^2\frac{u_j}{2}\Big(1-\nu^2\cos^2\frac{u_j}{2}\Big)\ \ge\ 2(1-\nu^2)\sum_j\sin^2\frac{u_j}2 .
\]
It vanishes only at $(u,\xi)=(0,0)$: there are no doublers.
\item On $L^2(\mathbb R^2)$, $\hat H^{\rm W}_\varepsilon=H_0+\varepsilon^2W^{\rm W}+O(\varepsilon^4)$ in the sense of \cref{prop:H}, with
\[
W^{\rm W}=-\frac{1}{6m\hbar^2}\Big[\frac{\Omega^2}{4}\big(p_x^4+p_y^4\big)+\Ot\,\big(y\,p_x^3-x\,p_y^3\big)\Big],
\]
whose diagonal part is
\[
\Dg^{\rm W}=-\frac{g}{32}\Big[(N+1)(N+2)+2\NR\NL\Big]+\frac c8(\NR-\NL)(N+1).
\]
\item The conclusions of \cref{thm:asympt} hold with a single well. For $\nu\notin\{0,\pm\frac12\}$, the spectrum of $H^{\rm W}_\varepsilon$ in $[0,C\hbar W_0]$ is, up to $O(\mu^2)$,
\begin{keybox}
\begin{equation}
\begin{split}\frac{E^{\rm W}_{n_R,n_L}}{\hbar W_0}={}&(1-\nu)\big(n_R+\tfrac12\big)+(1+\nu)\big(n_L+\tfrac12\big)\\&-\frac\mu{32}\Big[(n+1)(n+2)+2n_Rn_L\Big]+\frac{\mu\nu}8(n_R-n_L)(n+1).\end{split}
\label{eq:spectrumW}
\end{equation}
\end{keybox}
\noindent In particular, the low-lying spectrum of $H^{\rm W}_\varepsilon$ converges to that of $H_0$ as $\varepsilon\to0$, level by level and with multiplicities.
\end{enumerate}
\end{proposition}

\begin{proof}
(a) By \cref{lem:semiclassical}, only the kinetic part of the symbol changes, from $\frac12|s|^2$ to $2\sum_j\sin^2(u_j/2)$. Completing the square as in \cref{eq:symbol} leaves $2\sum_j\sin^2(u_j/2)-\frac{\nu^2}2|s|^2$, and $\sin^2u_j=4\sin^2(u_j/2)\cos^2(u_j/2)$ gives the stated form. Since $|\nu|<1$, the bracket is at least $1-\nu^2>0$, so $p^{\rm W}=0$ forces $\sin(u_j/2)=0$, i.e.\ $u=0$, and then $\xi=0$. The Hessian at the origin is the same as for $p$.
(b) $4\sin^2(s/2)=s^2-s^4/12+O(s^6)$, whereas $\sin^2s=s^2-s^4/3+O(s^6)$: the quartic kinetic coefficient of \cref{prop:H} is divided by $4$, and the angular term is unchanged. In the proof of \cref{thm:normal}, the contribution of $p_x^4+p_y^4$ is therefore multiplied by $\frac14$, which gives $\Dg^{\rm W}$.
(c) The proofs of \cref{thm:asympt}(a) and (b) apply verbatim, with one well instead of four; \cref{eq:spectrumW} is the diagonal of $\Dg^{\rm W}$, by \cref{lem:id}(b) and the non-resonance argument of \cref{thm:spectrum}.
\end{proof}

\begin{remark}[What is universal]\label{rem:universal}
The zeroth-order spectrum is universal, while the order-$\varepsilon^2$ kinetic coefficients depend on the discretisation: $-\frac g8$ for symmetric differences and $-\frac g{32}$ for the Laplacian. The angular (Larmor) correction $\frac c8(\NR-\NL)(N+1)$ is the same in both, since it comes from the symmetric difference in the angular term. In the off-diagonal part, the kinetic coefficients are also divided by $4$; in particular the $(4,0)$ coefficient becomes $(c-g/4)/48$, which no longer vanishes when $\omega_R=0$, so that the critical line becomes genuinely resonant for $H^{\rm W}_\varepsilon$. Numerically, for $\theta=0.4$, $\tb=0.2$, the lattice spectrum of $H^{\rm W}_\varepsilon$ below $3\hbar W_0$ contains exactly the predicted levels, with first-order errors $1.2\times10^{-4}$, $2.9\times10^{-5}$ and $7.2\times10^{-6}$ for $\mu=0.04$, $0.02$, $0.01$, i.e.\ $0.07\,\mu^2$.
\end{remark}

\subsection{\texorpdfstring{Exact solution on the line $\tb=-m^2\omega^2\theta$}{Exact solution on the line thetabar = -m2 omega2 theta}}\label{sec:mathieu}
%=====================================================================

\begin{theorem}[Mathieu form]\label{thm:mathieu}
Let $\Ot=0$ and $r_0=0$. Under the map of \cref{lem:krep}, $H^0_\varepsilon=\mathcal M\otimes1+1\otimes\mathcal M$ on $L^2(\T)\otimes L^2(\T)$, with
\[
\mathcal M=-E_\varepsilon\,\frac{d^2}{du^2}+V_\varepsilon\,(1-\cos2u),\qquad E_\varepsilon=\frac{\hbar W_0\mu}{2},\qquad V_\varepsilon=\frac{\Omega^2\hbar^2}{4m\varepsilon^2},\qquad \mathrm{Dom}(\mathcal M)=H^2(\T).
\]
The spectrum of $\mathcal M$ is
\[
\big\{E_\varepsilon\,(a_n(q)+2q),\ E_\varepsilon\,(b_{n+1}(q)+2q)\ :\ n\in\mathbb N\big\},\qquad q=\frac1{4\mu^2},
\]
where $a_n$ and $b_n$ are the characteristic values of the Mathieu functions $\mathrm{ce}_n$ and $\mathrm{se}_n$~\cite{DLMF}; the eigenfunctions are $\mathrm{ce}_n(u+\frac\pi2,q)$ and $\mathrm{se}_{n+1}(u+\frac\pi2,q)$. On the lattice, the amplitudes $\varphi_j$ on the sites $x=\varepsilon j$ satisfy
\[
(a-j^2)\,\varphi_j+q\,(\varphi_{j+2}+\varphi_{j-2})=0 .
\]
In two dimensions, each level appears in four nearly degenerate copies, one per well of \cref{sec:rigorous}.
\end{theorem}

\begin{proof}
For $\Ot=0$ we have $\Ob=\Omega$, and \cref{eq:Hexact} separates. By \cref{lem:krep}, $(p^\varepsilon)^2=\frac{\hbar^2}{\varepsilon^2}\sin^2u$ and $x^2=-\varepsilon^2\partial_u^2$, so
\[
\frac{\Omega^2}{2m}(p^\varepsilon)^2+\frac{m\omega^2\Ob^2}{2}x^2=-\frac{\varepsilon^2g}{2}\,\partial_u^2+V_\varepsilon(1-\cos2u),\qquad \frac{\varepsilon^2g}2=E_\varepsilon .
\]
The operator $\mathcal M$ is a regular periodic Sturm--Liouville operator, self-adjoint on $H^2(\T)$ with compact resolvent~\cite{ReedSimon}. With $v=u+\frac\pi2$, the equation $\mathcal M\psi=E\psi$ becomes the Mathieu equation
\[
\psi''+(a-2q\cos2v)\,\psi=0,\qquad a=\frac{E-V_\varepsilon}{E_\varepsilon},\qquad q=\frac{V_\varepsilon}{2E_\varepsilon}=\frac1{4\mu^2},
\]
since $\frac{V_\varepsilon}{E_\varepsilon}=\frac{\Omega^2\hbar^2}{2m^2\omega^2\Ob^2\varepsilon^4}=\frac1{2\mu^2}$. Its $2\pi$-periodic solutions are $\mathrm{ce}_n$ and $\mathrm{se}_{n+1}$. The recurrence follows by inserting $\psi=\sum_j\varphi_je^{-iju}$ and using $\cos(2u)\,e^{-iju}=\frac12\big(e^{-i(j-2)u}+e^{-i(j+2)u}\big)$.
\end{proof}

\begin{corollary}\label{cor:mathieu}
As $\mu\to0$, with $\varsigma=2n+1$,
\[
\frac{E_n}{\hbar W_0}=\frac \varsigma2-\frac{\varsigma^2+1}{16}\,\mu-\frac{\varsigma^3+3\varsigma}{128}\,\mu^2-\frac{5\varsigma^4+34\varsigma^2+9}{2048}\,\mu^3+O(\mu^4),
\]
and the eigenvalues associated with $\mathrm{ce}_n$ and $\mathrm{se}_{n+1}$ differ by
\[
\Delta E_n=\hbar W_0\,\frac{2^{3n+3}}{n!\sqrt\pi}\,\mu^{-(n+\frac12)}\,e^{-2/\mu}\big(1+O(\mu)\big).
\]
The first-order term agrees with \cref{prop:nu0}.
\end{corollary}

\begin{proof}
Insert $\sqrt q=1/2\mu$ in the asymptotic expansion of $a_n$ and $b_{n+1}$~\cite[Eq.~28.8.1]{DLMF} and multiply by $E_\varepsilon$. For the splitting, use~\cite[Eq.~28.8.2]{DLMF},
\[
b_{n+1}-a_n\sim\frac{2^{4n+5}}{n!}\sqrt{\frac2\pi}\;q^{\frac n2+\frac34}e^{-4\sqrt q},\qquad 4\sqrt q=\frac2\mu .
\]
Finally, $\frac{\varsigma^2+1}{16}=\frac{2n^2+2n+1}{8}$, and summing over the two directions gives \cref{prop:nu0}.
\end{proof}

\begin{remark}
For $\theta=\tb=0$ we recover~\cite{Chalbaud}. \Cref{cor:mathieu} confirms \cref{thm:asympt} on the line $\nu=0$ to third order, and the splitting measures the size of the exponentially small terms. For $r_0\neq0$ the fibre carries a Bloch phase; numerically, the two members of each doublet move within the interval spanned by their values at $r_0=0$, in agreement with Floquet theory~\cite[§28.12]{DLMF}. The finite-difference operator on $L^2(\mathbb R)$ therefore has exponentially narrow bands.
\end{remark}

%=====================================================================
\section{Eigenfunctions and coherent states}\label{sec:states}

\subsection{Eigenfunctions as polynomials}\label{sec:eigenfunctions}
%=====================================================================

We use the complex coordinate $w=(x+iy)/\lambda$ and the derivatives $\partial_w=\frac\lambda2(\partial_x-i\partial_y)$, $\partial_{\bar w}=\frac\lambda2(\partial_x+i\partial_y)$.

\begin{theorem}[Eigenfunctions of $H_0$]\label{thm:hermite}
Define the complex Hermite polynomials of Itô~\cite{Ito,Ghanmi} by
\[
\Hc_{0,0}=1,\qquad \Hc_{p+1,q}=\big(w-\partial_{\bar w}\big)\Hc_{p,q},\qquad \Hc_{p,q+1}=\big(\bar w-\partial_w\big)\Hc_{p,q}.
\]
\begin{enumerate}[label=(\alph*)]
\item The eigenfunctions of $H_0$ are $\displaystyle\psi_{n_R,n_L}=\frac{\Hc_{n_R,n_L}(w,\bar w)\,e^{-|w|^2/2}}{\lambda\sqrt{\pi\,n_R!\,n_L!}}$.
\item Generating function: $\displaystyle\sum_{p,q}\Hc_{p,q}\,\frac{s^pt^q}{p!\,q!}=e^{sw+t\bar w-st}$.
\item Explicit form: $\displaystyle\Hc_{p,q}=\sum_{k=0}^{\min(p,q)}(-1)^kk!\binom pk\binom qk\,w^{p-k}\bar w^{q-k}$.
\item Laguerre form: for $p\ge q$, $\Hc_{p,q}=(-1)^qq!\,w^{p-q}L_q^{(p-q)}(|w|^2)$.
\item Cartesian form: with $N=p+q$, $a=N-b$ and $\xi_j=x_j/\lambda$,
\[
\Hc_{p,q}=\frac{p!\,q!}{2^{N}}\sum_{b=0}^{N}\binom Nq\frac{i^b\,K_q(b;\tfrac12,N)}{a!\,b!}\,H_a(\xi_x)\,H_b(\xi_y),
\]
where $K_q(b;\frac12,N)$ is a Krawtchouk polynomial~\cite{KLS,Koornwinder}.
\item Orthogonality: $\displaystyle\int\Hc_{p,q}\overline{\Hc_{p',q'}}\,e^{-|w|^2}d^2w=\pi\,p!\,q!\,\delta_{pp'}\delta_{qq'}$.
\end{enumerate}
\end{theorem}

\begin{proof}
(a) By \cref{eq:xp}, $b_j=\frac1{\sqrt2}(\xi_j+\partial_{\xi_j})$, hence $\bRd=\frac12(w-2\partial_{\bar w})$ and $\bLd=\frac12(\bar w-2\partial_w)$. The vacuum is $e^{-|w|^2/2}/(\lambda\sqrt\pi)$, and the Leibniz rule gives $\bRd(fe^{-|w|^2/2})=(wf-\partial_{\bar w}f)e^{-|w|^2/2}$ and $\bLd(fe^{-|w|^2/2})=(\bar wf-\partial_wf)e^{-|w|^2/2}$. \Cref{thm:H0} concludes.
(b) The recursion gives $\partial_sG=(w-\partial_{\bar w})G$ and $\partial_tG=(\bar w-\partial_w)G$ with $G(0,0)=1$; these equations determine $G$, and $e^{sw+t\bar w-st}$ satisfies them.
(c) Expand $e^{sw}e^{t\bar w}e^{-st}$.
(d) Put $i=q-k$ in $L_q^{(\alpha)}(r)=\sum_i\binom{q+\alpha}{q-i}(-r)^i/i!$.
(e) With $u_1=\frac{s+t}2$ and $u_2=\frac{i(s-t)}2$, we have $u_1^2+u_2^2=st$ and $sw+t\bar w-st=(2\xi_xu_1-u_1^2)+(2\xi_yu_2-u_2^2)$. The Hermite generating function then gives the coefficient of $s^pt^q$ in $(s+t)^a(s-t)^b$, which equals $\binom NqK_q(b;\frac12,N)$ by the generating function $(1-\tau)^b(1+\tau)^{N-b}=\sum_n\binom NnK_n(b;\frac12,N)\tau^n$~\cite{KLS}.
(f) This is the orthonormality of the states $\ket{p,q}$.
\end{proof}

\paragraph{First-order eigenfunctions.}

\begin{proposition}[First-order eigenfunctions; formal]\label{prop:eigfun}
Assume that the eigenvalue of $H_0$ containing $(n_R,n_L)$ is simple (for instance $\omega_R/\omega_L\notin\mathbb Q$), and $\nu\notin\{0,\pm\frac12\}$. Then
\begin{keybox}
\begin{equation}
\Psi_{n_R,n_L}=\frac{e^{-|w|^2/2}}{\lambda\sqrt\pi}\Bigg[\frac{\Hc_{n_R,n_L}}{\sqrt{n_R!\,n_L!}}+\sum_dC_d\,\frac{\Hc_{n_R+d_R,\,n_L+d_L}}{\sqrt{(n_R+d_R)!\,(n_L+d_L)!}}\Bigg]+O(\mu^2),
\label{eq:Psi1}
\end{equation}
\end{keybox}
\noindent where the sum runs over the 14 displacements $\pm d$ of \cref{tab:W}, with coefficients $C_d$ given in \cref{tab:C}. Each $\Psi_{n_R,n_L}$ is a Gaussian times a polynomial of degree $n_R+n_L+4$, normalised up to $O(\mu^2)$.
\end{proposition}

\begin{table}[t]
\centering
\small
\renewcommand{\arraystretch}{1.6}
\begin{tabular}{@{}l l@{}}
\toprule
$d$ & $C_d(n_R,n_L)$, \quad with $\up nk=(n+1)\cdots(n+k)$ and $\dn nk=n(n-1)\cdots(n-k+1)$\\
\midrule
$(1,1)$ & $-\frac\mu2\sqrt{(n_R+1)(n_L+1)}\,\big[\frac12+(\frac14-\frac\nu8)n_R+(\frac14+\frac\nu8)n_L\big]$\\
$(-1,-1)$ & $+\frac\mu2\sqrt{n_Rn_L}\,\big[\frac12+(\frac14-\frac\nu8)(n_R-1)+(\frac14+\frac\nu8)(n_L-1)\big]$\\
$(2,2)$\,;\,$(-2,-2)$ & $+\frac{\mu}{32}\sqrt{\up{n_R}2\up{n_L}2}$\,;\quad $-\frac{\mu}{32}\sqrt{\dn{n_R}2\dn{n_L}2}$\\
$(2,-2)$\,;\,$(-2,2)$ & $-\frac{\mu}{32\nu}\sqrt{\up{n_R}2\dn{n_L}2}$\,;\quad $+\frac{\mu}{32\nu}\sqrt{\dn{n_R}2\up{n_L}2}$\\
$(3,-1)$\,;\,$(-3,1)$ & $-\frac{\mu(2-\nu)}{48(1-2\nu)}\sqrt{\up{n_R}3\,n_L}$\,;\quad $+\frac{\mu(2-\nu)}{48(1-2\nu)}\sqrt{\dn{n_R}3\,(n_L+1)}$\\
$(1,-3)$\,;\,$(-1,3)$ & $+\frac{\mu(2+\nu)}{48(1+2\nu)}\sqrt{(n_R+1)\,\dn{n_L}3}$\,;\quad $-\frac{\mu(2+\nu)}{48(1+2\nu)}\sqrt{n_R\,\up{n_L}3}$\\
$(4,0)$\,;\,$(-4,0)$ & $+\frac{\mu}{192}\sqrt{\up{n_R}4}$\,;\quad $-\frac{\mu}{192}\sqrt{\dn{n_R}4}$\\
$(0,4)$\,;\,$(0,-4)$ & $+\frac{\mu}{192}\sqrt{\up{n_L}4}$\,;\quad $-\frac{\mu}{192}\sqrt{\dn{n_L}4}$\\
\bottomrule
\end{tabular}
\caption{Coefficients $C_d$ of the first-order eigenfunctions (\cref{prop:eigfun}).}
\label{tab:C}
\end{table}

\begin{proof}
For a simple level, Rayleigh--Schrödinger theory gives
\[
\Psi=\ket n+\varepsilon^2\sum_{m\neq n}\frac{\bra mW\ket n}{E^{(0)}_n-E^{(0)}_m}\ket m ,
\]
and only $m=n\pm d$ contribute (\cref{thm:normal}). With $E^{(0)}_n-E^{(0)}_{n+d}=-\hbar\omega_d$ and \cref{lem:id}(b),
\[
C_d=-\mu\,\frac{\bra{n+d}W\ket n/g}{\omega_d/W_0}.
\]
The matrix elements follow from $(\bRd)^k\ket{n_R}=\sqrt{\up{n_R}k}\ket{n_R+k}$ and $\bR^k\ket{n_R}=\sqrt{\dn{n_R}k}\ket{n_R-k}$. For example, $W_{(1,1)}\dg\ket n=\sqrt{n_Rn_L}\,[\frac g2+\beta(n_R-1)+\gamma(n_L-1)]\ket{n-(1,1)}$, with $\beta=\frac g4-\frac c8$ and $\gamma=\frac g4+\frac c8$. Dividing by $\omega_d/W_0$ (\cref{tab:W}) gives \cref{tab:C}, and \cref{thm:hermite}(a) gives the position representation.
\end{proof}

\begin{remark}[On the simplicity assumption]
If the level is degenerate, $P_E\Dg P_E$ is still diagonal, but the components of $\Psi$ along the other states of the level are fixed only at second order. They are $O(\mu)$ when two states of the level are connected by a sum of two displacements of \cref{tab:W} with vanishing total frequency, and $O(\mu^2)$ otherwise. The assumption cannot be dropped in general.
\end{remark}

\begin{corollary}[Two explicit examples]\label{cor:examples}
With $\xi_j=x_j/\lambda$,
\begin{align*}
\Psi_{0,0}&=\frac{e^{-|w|^2/2}}{\lambda\sqrt\pi}\Big[1+\mu\Big(\frac{\xi_x^4+\xi_y^4}{24}-\frac{3(\xi_x^2+\xi_y^2)}{8}+\frac5{16}\Big)\Big],\\
\Psi_{1,0}&=\frac{e^{-|w|^2/2}}{\lambda\sqrt\pi}\Big[\Big(1+\tfrac{\mu(15-2\nu)}{16}\Big)w-\tfrac{\mu(9-\nu)}{16}|w|^2w+\tfrac\mu{32}|w|^4w-\tfrac{\mu(1+\nu)}{16(1+2\nu)}\bar w^3+\tfrac\mu{192}\big(w^5+w\bar w^4\big)\Big].
\end{align*}
At first order, $\Psi_{0,0}$ does not depend on $\nu$: in the ground state the angular term enters only through the length $\lambda$.
\end{corollary}

\begin{proof}
For the ground state, only $d\in\{(1,1),(2,2),(4,0),(0,4)\}$ contribute, with $C=-\frac\mu4,\ \frac\mu{16},\ \frac{\sqrt{24}}{192}\mu,\ \frac{\sqrt{24}}{192}\mu$. We use $\Hc_{1,1}=|w|^2-1$, $\Hc_{2,2}=|w|^4-4|w|^2+2$, $\Hc_{4,0}=w^4$ and $w^4+\bar w^4=2(\xi_x^4-6\xi_x^2\xi_y^2+\xi_y^4)$; the coefficient of $\xi_x^2\xi_y^2$ is $\frac2{32}-\frac{12}{192}=0$. The $\nu$-dependent entries of \cref{tab:C} vanish at $n_R=n_L=0$.

\par For the state $(1,0)$, the contributing displacements are $(1,1),(2,2),(-1,3),(4,0),(0,4)$. Divided by the norms $\sqrt2,\sqrt{12},\sqrt6,\sqrt{120},\sqrt{24}$, they give $-\frac{\mu(6-\nu)}{16}$, $\frac\mu{32}$, $-\frac{\mu(2+\nu)}{48(1+2\nu)}$, $\frac\mu{192}$ and $\frac\mu{192}$. We then insert $\Hc_{2,1}=w|w|^2-2w$, $\Hc_{3,2}=w|w|^4-6w|w|^2+6w$, $\Hc_{0,3}=\bar w^3$, $\Hc_{5,0}=w^5$ and $\Hc_{1,4}=w\bar w^4-4\bar w^3$.
\end{proof}

%=====================================================================
\subsection{Coherent states}\label{sec:coherent}
%=====================================================================

\begin{definition}
For $\alpha=(\aR,\aL)\in\mathbb C^2$, the coherent state $\ket\alpha$ is the normalised joint eigenvector of $\bR$ and $\bL$ with eigenvalues $\aR$ and $\aL$~\cite{Glauber,Perelomov}.
\end{definition}

Since $\bR$ and $\bL$ are unitary combinations of $b_x$ and $b_y$, $\ket\alpha$ is also a Cartesian coherent state. The content of this section is therefore not the construction, but the noncommutative and lattice physics these states reveal.

\begin{proposition}\label{thm:cs}
\begin{enumerate}[label=(\alph*)]
\item $\displaystyle\ket\alpha=e^{-(|\aR|^2+|\aL|^2)/2}\sum_{p,q}\frac{\aR^p\aL^q}{\sqrt{p!\,q!}}\ket{p,q}=D(\alpha)\ket{0,0}$, with $D(\alpha)=e^{\aR\bRd-\bar\aR\bR+\aL\bLd-\bar\aL\bL}$; it is unique up to a phase.
\item The quantum numbers $(n_R,n_L)$ follow independent Poisson laws with means $|\aR|^2$ and $|\aL|^2$.
\item Resolution of the identity: $\displaystyle\int\frac{d^2\aR\,d^2\aL}{\pi^2}\,\ket\alpha\bra\alpha=1$.
\item The wavefunction is
\[
\Psi_\alpha=\frac{1}{\lambda\sqrt\pi}\exp\Big(-\frac{|w|^2}2+\aR w+\aL\bar w-\aR\aL-\frac{|\aR|^2+|\aL|^2}2\Big),
\]
whose density is a Gaussian centred at $w_\alpha$:
\[
|\Psi_\alpha|^2=\frac{e^{-|w-w_\alpha|^2}}{\pi\lambda^2},\quad w_\alpha=\bar\aR+\aL .
\]
\end{enumerate}
\end{proposition}

\begin{proof}
(a) The condition $\bR\ket\alpha=\aR\ket\alpha$ gives $\sqrt p\,c_{p,q}=\aR\,c_{p-1,q}$, and similarly for $\bL$; normalisation fixes $|c_{0,0}|$. The Baker--Campbell--Hausdorff formula with the central commutator $|\aR|^2$ gives $D(\alpha)$.
(b) This follows from $|c_{p,q}|^2$.
(c) Use $\int e^{-|\alpha|^2}\alpha^p\bar\alpha^{p'}d^2\alpha/\pi=p!\,\delta_{pp'}$.
(d) Combine \cref{thm:hermite}(a) and (b) with $s=\aR$, $t=\aL$.
\end{proof}

\begin{proposition}[Dynamics in the continuum]\label{thm:dyn}
Up to a phase, $e^{-iH_0t/\hbar}\ket\alpha$ is the coherent state with parameters $(\aR e^{-i\omega_Rt},\aL e^{-i\omega_Lt})$. The variances $\Delta x^2=\Delta y^2=\lambda^2/2$ and $\Delta p_x^2=\Delta p_y^2=\hbar^2/2\lambda^2$ are constant, and
\begin{keybox}
\begin{equation}
\moy{x+iy}(t)=\lambda\,e^{-i\nu W_0t}\Big[\bar\aR\,e^{iW_0t}+\aL\,e^{-iW_0t}\Big].
\label{eq:larmor}
\end{equation}
\end{keybox}
\end{proposition}

\begin{proof}
Apply $e^{-iH_0t/\hbar}$ term by term in \cref{thm:cs}(a). By \cref{lem:complex}, $\moy{x+iy}=\lambda(\bar\aR+\aL)$; then substitute $\omega_{R,L}=W_0(1\mp\nu)$. The variances are those of Cartesian coherent states.
\end{proof}

\Cref{eq:larmor} describes an ellipse traversed at frequency $W_0$ that precesses at the rate $\nu W_0=\Ot/m$: this is Larmor precession, discussed in \cref{sec:interpretation}.

\paragraph{Minimal uncertainty and the critical line.}

\begin{theorem}[Noncommutative uncertainties]\label{thm:unc}
Let $\varepsilon=0$. In every coherent state,
\begin{gather*}
\moy{X+iY}=\Big(\lambda-\frac{\theta}{2\lambda}\Big)\bar\aR+\Big(\lambda+\frac{\theta}{2\lambda}\Big)\aL,\\
\Delta X^2=\Delta Y^2=\frac{\lambda^2}2+\frac{\theta^2}{8\lambda^2},\qquad
\Delta P_x^2=\Delta P_y^2=\frac{\hbar^2}{2\lambda^2}+\frac{\tb^2\lambda^2}{8\hbar^2}.
\end{gather*}
Moreover:
\begin{enumerate}[label=(\roman*)]
\item $\Delta X\,\Delta Y=|\theta|/2$ if and only if $\lambda^2=|\theta|/2$;
\item $\Delta P_x\,\Delta P_y=|\tb|/2$ if and only if $\lambda^2=2\hbar^2/|\tb|$;
\item if $\theta\tb>0$, $\Delta X\,\Delta P_x=\frac\hbar2\big(1+\frac{\theta\tb}{4\hbar^2}\big)$ if and only if $(\tb-m^2\omega^2\theta)(1-\theta\tb/4\hbar^2)=0$; if $\theta\tb<0$, this relation is never saturated;
\item on the critical line $\theta\tb=4\hbar^2$, the three relations of \cref{lem:algebra} are saturated simultaneously.
\end{enumerate}
\end{theorem}

\begin{proof}
We have $X+iY=z+\frac{i\theta}{2\hbar}p_+$, with $\moy z=\lambda(\bar\aR+\aL)$ and $\moy{p_+}=\frac{i\hbar}{\lambda}(\bar\aR-\aL)$. Since $x$ and $p_y$ belong to different Cartesian modes, $\Delta X^2=\Delta x^2+\frac{\theta^2}{4\hbar^2}\Delta p_y^2$; the other variances are similar.

\par Statements (i) and (ii) follow from the arithmetic--geometric mean inequality, with equality if and only if the two terms are equal.

\par For (iii), let $a=\frac{\lambda^2}2$, $b=\frac{\theta^2}{8\lambda^2}$, $c'=\frac{\hbar^2}{2\lambda^2}$, $d'=\frac{\tb^2\lambda^2}{8\hbar^2}$. By Cauchy--Schwarz,
\[
(a+b)(c'+d')\ge\big(\sqrt{ac'}+\sqrt{bd'}\big)^2=\frac{\hbar^2}4\Big(1+\frac{|\theta\tb|}{4\hbar^2}\Big)^2,
\]
with equality if and only if $ad'=bc'$, i.e.\ $\lambda^4=\hbar^2|\theta/\tb|$. If $\theta\tb<0$, the Robertson bound $\frac\hbar2|1+\theta\tb/4\hbar^2|$ is strictly smaller. If $\theta\tb>0$, using $\lambda^4=\frac{\hbar^2(1+a_1)}{m^2\omega^2(1+b_1)}$ (notation of \cref{lem:id}), the condition reads $(1+a_1)\tb=m^2\omega^2\theta(1+b_1)$, which factorises as $(\tb-m^2\omega^2\theta)(1-\frac{\theta\tb}{4\hbar^2})=0$.

\par Finally, for (iv): if $\theta\tb=4\hbar^2$, then $b_1=1/a_1$, so $\Omega/\Ob=\sqrt{a_1}=m\omega|\theta|/2\hbar$ and $\lambda^2=|\theta|/2=2\hbar^2/|\tb|$.
\end{proof}

\begin{theorem}[The critical line]\label{thm:critical}
Let $\theta\tb=4\hbar^2$ and $\varepsilon=0$. Then $P_x=\frac{2\hbar}{\theta}\,Y$ and $P_y=-\frac{2\hbar}{\theta}\,X$. Moreover:
\begin{itemize}
\item if $\theta,\tb>0$ ($\nu=1$), then $X+iY=2\lambda\,\bL$ and $H_0=\hbar\omega_L(\NL+\frac12)$ with $\omega_L=2W_0$;
\item if $\theta,\tb<0$ ($\nu=-1$), then $X+iY=2\lambda\,\bRd$ and $H_0=\hbar\omega_R(\NR+\frac12)$ with $\omega_R=2W_0$.
\end{itemize}
In both cases, all physical observables commute with the other mode.
\end{theorem}

\begin{proof}
Since $\frac{\tb}{2\hbar}=\frac{2\hbar}{\theta}$, we get $\frac{2\hbar}{\theta}Y=\frac{2\hbar}\theta y+p_x=P_x$, and similarly for $P_y$. By \cref{lem:complex}, $X+iY=\lambda(\bRd+\bL)-\frac{\theta}{2\lambda}(\bRd-\bL)$, and $\lambda^2=|\theta|/2$ by \cref{thm:unc}(iv): for $\theta>0$, $\theta/2\lambda=\lambda$, and for $\theta<0$, $\theta/2\lambda=-\lambda$. Finally, \cref{lem:id}(a) gives $\omega_R\omega_L=0$.
\end{proof}

\begin{remark}[The hidden mode and the lattice]\label{rem:hidden}
At $\varepsilon=0$, the mode that disappears from the observables on the critical line is a redundancy of the Bopp representation, and the physical system has a single degree of freedom~\cite{NP,BNS}. The lattice correction $W$, however, is a polynomial in the auxiliary variables $(x,p)$ and involves both modes: it lifts the infinite degeneracy and couples the hidden mode to the physical one. On the critical line, the lattice model is therefore a discretisation of the two-dimensional auxiliary description (\cref{rem:repdep}), not of the one-degree-of-freedom noncommutative system. This is also where the perturbative description breaks down (\cref{rem:critical}).
\end{remark}

\subsection{Coherent states on the lattice}

\begin{proposition}[Lattice corrections]\label{prop:latunc}
We work on $L^2(\mathbb R^2)$ (\cref{sec:hilbert}), where $p^\varepsilon=(\hbar/\varepsilon)\sin(\varepsilon p/\hbar)$. Let $\bar p_j=\moy{p_j}$ in a coherent state. Define
\[
V(\bar p)=\frac{\hbar^2}{2\varepsilon^2}\Big[1-e^{-\mu}\cos\frac{2\varepsilon\bar p}{\hbar}\Big]-\frac{\hbar^2}{\varepsilon^2}\,e^{-\mu/2}\sin^2\frac{\varepsilon\bar p}{\hbar}.
\]
Then, exactly,
\begin{gather*}
\Delta X^2=\frac{\lambda^2}2+\frac{\theta^2}{4\hbar^2}V(\bar p_y),\qquad \Delta Y^2=\frac{\lambda^2}2+\frac{\theta^2}{4\hbar^2}V(\bar p_x),\qquad \Delta P_j^2=V(\bar p_j)+\frac{\tb^2\lambda^2}{8\hbar^2},\\
\moy{I_0}=\frac{e^{-\mu/4}}2\Big[\cos\frac{\varepsilon\bar p_x}\hbar+\cos\frac{\varepsilon\bar p_y}\hbar\Big].
\end{gather*}
If $\lambda^2=|\theta|/2$, then for every coherent state
\begin{keybox}
\[
\Delta X\,\Delta Y-\frac{|\theta|}{2}\,\big|\moy{I_0}\big|=O(\mu^2),
\]
\end{keybox}
\noindent with value $\frac{5|\theta|}{192}\mu^2+O(\mu^3)$ at $\bar p=0$. The same holds for $\Delta P_x\Delta P_y-\frac{|\tb|}2|\moy{I_0}|$ when $\lambda^2=2\hbar^2/|\tb|$. Hence, on the critical line, coherent states saturate the lattice uncertainty relations to first order in $\varepsilon^2$, for every $\alpha$.
\end{proposition}

\begin{proof}
In a coherent state the momentum distribution is Gaussian, with mean $\bar p_j$ and variance $\hbar^2/2\lambda^2$, and $x$ is independent of $p_y$. With $k=p/\hbar$ and $\varepsilon^2\mathrm{Var}\,k=\mu/2$,
\[
\moy{\cos\varepsilon k}=e^{-\mu/4}\cos\varepsilon\bar k,\qquad \moy{\sin^2\varepsilon k}=\tfrac12\big(1-e^{-\mu}\cos2\varepsilon\bar k\big),\qquad \moy{\sin\varepsilon k}^2=e^{-\mu/2}\sin^2\varepsilon\bar k,
\]
which give $V$ and $\moy{I_0}$. Expanding, $V(\bar p)=\frac{\hbar^2}{2\lambda^2}\big[1-\mu(\lambda^2\bar k^2+\frac12)\big]+O(\mu^2)$, where $\bar k=\bar p/\hbar$. If $\lambda^2=|\theta|/2$, then
\[
\Delta X^2=\frac{|\theta|}2\Big[1-\frac\mu2\Big(\lambda^2\bar k_y^2+\frac12\Big)\Big],\qquad
\Delta X\,\Delta Y=\frac{|\theta|}{2}\Big[1-\frac\mu4\big(\lambda^2(\bar k_x^2+\bar k_y^2)+1\big)\Big]+O(\mu^2),
\]
which is also the expansion of $\frac{|\theta|}2\moy{I_0}$. At $\bar p=0$, with $a=\mu/2$, $\Delta X^2=\frac{|\theta|}4\big[1+\frac{1-e^{-2a}}{2a}\big]$ and $\frac{|\theta|}{2}\moy{I_0}=\frac{|\theta|}{2}e^{-a/2}$, whose difference is $\frac{|\theta|}4\cdot\frac{5a^2}{12}+O(a^3)$. The momentum case is identical. Finally, these computations are made on $L^2(\mathbb R^2)$; for the coherent state sampled on a lattice fibre, all moments differ by terms of order $e^{-c/\mu}$, because the Fourier transform of the Gaussian is negligible outside the first Brillouin zone.
\end{proof}

\paragraph{Kerr dynamics.}\label{sec:kerr}

\begin{proposition}[Kerr dynamics; formal]\label{thm:kerr}
Let $|\nu|<1$ with $\nu\notin\{0,\pm\frac12\}$, and let $H^{(2)}=\mathcal E(N_R^A,N_L^A)$ (\cref{thm:spectrum}). Then
\[
\frac{H^{(2)}}\hbar=\tilde\omega_RN^A_R+\tilde\omega_LN^A_L+\kappa_R(N_R^A)^2+\kappa_L(N_L^A)^2+\kappa_{RL}N_R^AN_L^A+\text{const},
\]
with $\kappa_{R,L}=-\frac{\mu W_0(1\mp\nu)}8$, $\kappa_{RL}=-\frac{\mu W_0}2$ and $\tilde\omega_{R,L}=W_0\big[(1\mp\nu)-\mu(3\mp\nu)/8\big]$. For the dressed coherent state $\ket\alpha_A=e^{-\varepsilon^2S}\ket\alpha$, the evolution generated by $H^{(2)}$ satisfies exactly
\begin{keybox}
\begin{equation}
\moy{\AR(t)}=\aR\,e^{-i(\tilde\omega_R+\kappa_R)t}\,\exp\Big[|\aR|^2\big(e^{-2i\kappa_Rt}-1\big)\Big]\,\exp\Big[|\aL|^2\big(e^{-i\kappa_{RL}t}-1\big)\Big].
\label{eq:kerr}
\end{equation}
\end{keybox}
\noindent For $\aL=0$, $|\moy{\AR(t)}|$ returns to $|\aR|$ at $T_{\rm rev}=\pi/|\kappa_R|=8\pi/[\mu W_0(1-\nu)]$. Under $H^{(2)}$, at $T_{\rm rev}/2$ the state is $e^{-\varepsilon^2S}$ applied to the cat state $\frac1{\sqrt2}\big(e^{\mp i\pi/4}\ket{\alpha'}+e^{\pm i\pi/4}\ket{-\alpha'}\big)$, with $|\alpha'|=|\aR|$.
\end{proposition}

\begin{proof}
The Kerr form follows from $(N+1)(N+2)=N_R^2+N_L^2+2N_RN_L+3N+2$, $(N_R-N_L)(N+1)=N_R^2-N_L^2+N_R-N_L$ and \cref{lem:id}(b).

\par For the evolution, since $\AR f(N^A)=f(N^A_R+1,N^A_L)\AR$, we have $e^{iH^{(2)}t/\hbar}\AR\,e^{-iH^{(2)}t/\hbar}=e^{-i\Delta t}\AR$ with $\Delta=\tilde\omega_R+\kappa_R+2\kappa_RN_R^A+\kappa_{RL}N_L^A$. As $\AR\ket\alpha_A=\aR\ket\alpha_A$, $\moy{\AR(t)}=\aR\moy{e^{-i\Delta t}}$, and for a Poisson variable $\moy{e^{-i\beta N}}=e^{|\alpha|^2(e^{-i\beta}-1)}$ (\cref{thm:cs}(b)).

\par For $\aL=0$ the modulus is $|\aR|e^{-|\aR|^2(1-\cos2\kappa_Rt)}$. At $\kappa_Rt=\mp\pi/2$, the phase $e^{\mp i\pi n^2/2}$ equals $1$ for even $n$ and $\mp i$ for odd $n$; splitting $\ket\beta$ into its even and odd parts $\frac12(\ket\beta\pm\ket{-\beta})$ gives the cat state. The linear terms only rotate $\alpha$ into $\alpha'$.
\end{proof}

\begin{remark}[Range of validity and second-order corrections]\label{rem:kerrvalid}
\Cref{thm:kerr} is exact for the truncated Hamiltonian $H^{(2)}$, but revivals occur at times $T_{\rm rev}\sim1/\mu W_0$, where the neglected terms of order $\mu^2$ matter. These terms are cubic in the quantum numbers (\cref{cor:mathieu}). On the line $\nu=0$ the second differences of the Mathieu levels give, for a Cartesian mode,
\[
\frac{E_{n+1}-2E_n+E_{n-1}}{\hbar W_0}=-\frac\mu2-\frac{3\mu^2}{16}\,(2n+1)+O(\mu^3),
\]
so that the effective Kerr coefficient is renormalised by a relative amount $\frac38\mu(2n+1)$ near the mean quantum number, and the revival moves to earlier times by $O(\mu\bar n)\,T_{\rm rev}$, with $\bar n=|\alpha|^2$. Inserting the spectrum of \cref{cor:mathieu} into the coherent-state sum predicts revivals at $0.915$, $0.958$ and $0.979\,T_{\rm rev}$ for $\mu=0.02$, $0.01$, $0.005$ ($\bar n=4$); the exact evolution on the lattice gives $0.911$, $0.956$ and $0.980\,T_{\rm rev}$. The revival time is therefore controlled by the second-order spectrum, and the first-order Kerr description is quantitative only for $\mu\bar n\ll1$.

Off the line $\nu=0$, \cref{fig:revival} compares \cref{eq:kerr} with the exact lattice evolution for $|\aR|^2=4$: the collapse is reproduced, and the revival occurs at $0.954\,T_{\rm rev}$ for $\mu=0.02$ and at $0.983\,T_{\rm rev}$ for $\mu=0.008$, a shift of about $2.3\mu\,T_{\rm rev}$, of the same origin. The cat state at $T_{\rm rev}/2$ is likewise a property of $H^{(2)}$: on the lattice it is formed only approximately, with a fidelity that, by the same estimate, degrades when $\mu\bar n^{3/2}$ is not small.
\end{remark}

%=====================================================================
%=====================================================================
\section{Physical interpretation}\label{sec:interpretation}
%=====================================================================

The previous sections were written in the language of operators and asymptotic expansions. We now explain what the results mean physically. The figures, which illustrate them numerically, are collected here.

\subsection{Noncommutativity as a magnetic field, and the parameter plane}

By \cref{thm:H0}, $H_0=\hbar W_0(N+1)-\frac{\Ot}{m}L_z$. For a particle of charge $Q$ and mass $m_{\rm p}$ in a uniform field $B$, in the symmetric gauge,
\[
\frac{(\boldsymbol p-Q\boldsymbol A_{\rm em})^2}{2m_{\rm p}}=\frac{\boldsymbol p^2}{2m_{\rm p}}-\frac{QB}{2m_{\rm p}}L_z+\frac{Q^2B^2}{8m_{\rm p}}\,(x^2+y^2) .
\]
Noncommutativity therefore acts as a magnetic field, with Larmor frequency
\[
\omega_{\rm Lar}=\frac{\Ot}{m}=\frac{\tb+m^2\omega^2\theta}{2\hbar m}.
\]
This is more than an analogy. For $\theta=0$ and $\tb=\hbar QB$, the momenta $P_x,P_y$ are the kinetic momenta of a charged particle, and $H_0$ is exactly the Fock--Darwin Hamiltonian~\cite{Fock,Darwin} of a charge in a harmonic trap and a magnetic field. \Cref{thm:dyn} makes the analogy visible: a coherent wave packet moves without spreading on an ellipse that precesses at $\omega_{\rm Lar}$.

\begin{figure}[t]
\centering
\includegraphics[width=0.5\linewidth]{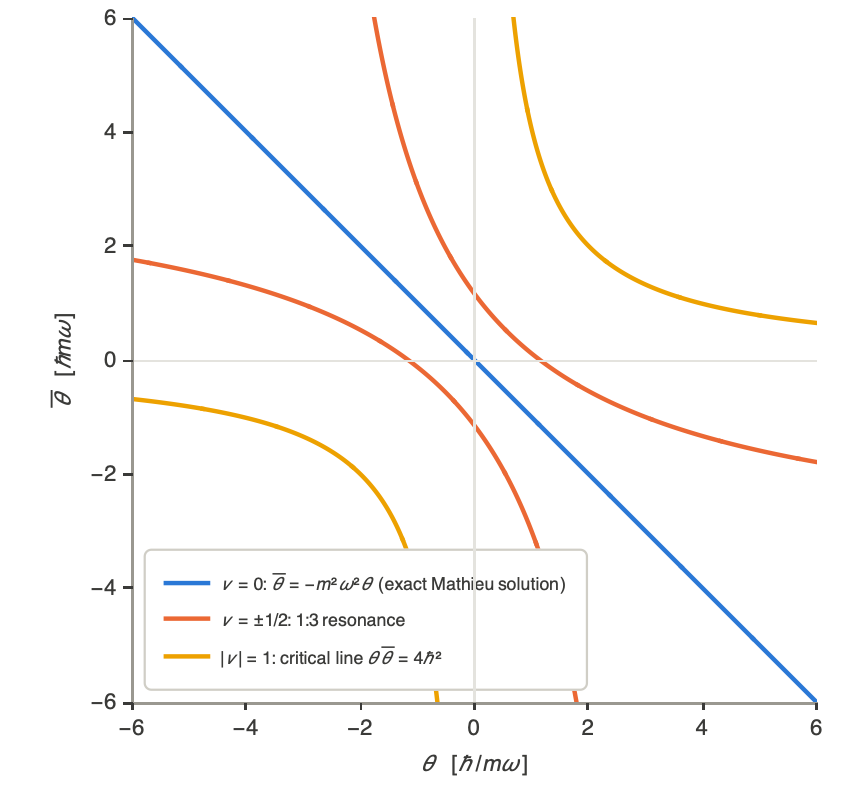}
\caption{The $(\theta,\tb)$ plane: first-order resonant curves of the lattice correction (\cref{prop:selection}). The line $\nu=0$ carries the exact Mathieu solution; the hyperbola $\theta\tb=4\hbar^2$ is the critical line. Here $\theta$ is in units of $\hbar/m\omega$ and $\tb$ in units of $\hbar m\omega$.}
\label{fig:plane}
\end{figure}

\Cref{fig:plane} summarises how the physics depends on $(\theta,\tb)$. On the line $\tb=-m^2\omega^2\theta$ the contributions of $\theta$ and $\tb$ to the effective field cancel: there is no precession, the lattice axes are distinguished, and the problem is solved by Mathieu functions. On the curves $\nu=\pm\frac12$ the lattice resonantly converts three quanta of one circular mode into one quantum of the other (\cref{prop:13}). On the hyperbola $\theta\tb=4\hbar^2$ one normal mode becomes soft, since $\omega_R\omega_L=\omega^2(1-\theta\tb/4\hbar^2)^2$.

\subsection{Lattice effects: softening, square symmetry and doublers}

\paragraph{Maximal momentum and softening.} On each lattice fibre, positions are discrete and $|p^\varepsilon|\le\hbar/\varepsilon$, with $[x,p^\varepsilon]=i\hbar\cos\varepsilon k$. The lattice thus imposes a \emph{maximal momentum}, the opposite of the generalised uncertainty principle, which imposes a minimal length through a growing commutator~\cite{Kempf95}. The kinetic energy grows more slowly than $p^2$. As a result, all first-order corrections in \cref{thm:spectrum} are negative and grow like $n^2$, and the frequency of a wave packet decreases with its amplitude (\cref{thm:kerr}), as for a pendulum. The lattice also weakens the effective magnetic field: by \cref{eq:W0}, in the shell $n$, the Larmor term is multiplied by $1-\varepsilon^2\moy{p^2}/8\hbar^2$, with $\moy{p^2}=\hbar^2(n+1)/\lambda^2$.

\paragraph{Square symmetry.} The selection rule $\Delta\ell\in\{0,\pm4\}$ expresses the $C_4$ symmetry of the lattice. Vortex states, which carry angular momentum $\hbar\ell$, acquire admixtures of angular momentum $\ell\pm4$: in \cref{cor:examples}, $\Psi_{1,0}$ (with $\ell=1$) contains $\bar w^3$ (with $\ell=-3$), and the ground state acquires the term $\xi_x^4+\xi_y^4$, so that its density contours are rounded squares aligned with the lattice. When $\Ot=0$, the natural states oscillate along $x$ or along $y$ (\cref{prop:nu0}), and noncommutativity couples them only through a tunnelling splitting proportional to $\Ot^{\,n}$ (\cref{prop:LMG}).

\begin{figure}[t]
\centering
\includegraphics[width=0.6\linewidth]{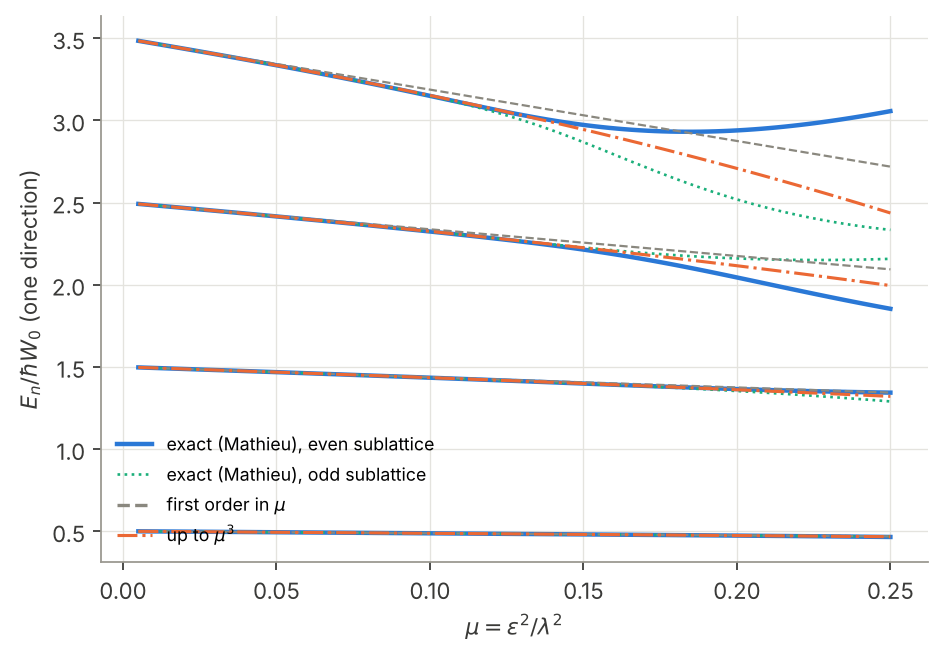}
\caption{Exact one-dimensional levels on the line $\Ot=0$ (\cref{thm:mathieu}), compared with \cref{cor:mathieu} at first and third order, as functions of $\mu=\varepsilon^2/\lambda^2$.}
\label{fig:mathieu}
\end{figure}

\paragraph{Doublers and staggered ground states.} The symmetric difference has zeros of $\sin\varepsilon k$ at the edge of the Brillouin zone, so the spectrum has four branches (\cref{thm:asympt}), the bosonic counterpart of fermion doubling~\cite{NN}. On the line $\Ot=0$ the copies are exactly degenerate up to the tunnelling splitting of \cref{cor:mathieu}, which is visible in \cref{fig:mathieu}. Off this line, staggering reverses one lattice momentum, and the Larmor coupling $y\,p_x-x\,p_y$ becomes $-(y\,p_x+x\,p_y)$, a squeezing-type coupling. The doubler frequency is $\sqrt{\omega_R\omega_L}$, the geometric mean of the two smooth frequencies, which is lower than their arithmetic mean $W_0$. Hence, for every $\nu\neq0$, the lattice ground state is a staggered state (\cref{cor:gs,tab:branches}). The continuum interpretation of \cref{sec:perturbation,sec:states} applies to the smooth branch. With the Wilson-improved Hamiltonian of \cref{prop:wilson} the doublers disappear and the ground state is the smooth one: the staggered ground state is a property of the symmetric discretisation, not of noncommutativity alone. It is physical only in systems whose kinetic dispersion genuinely vanishes at the edge of the Brillouin zone.

\subsection{Quantum dynamics}

\begin{figure}[t]
\centering
\includegraphics[width=0.96\linewidth]{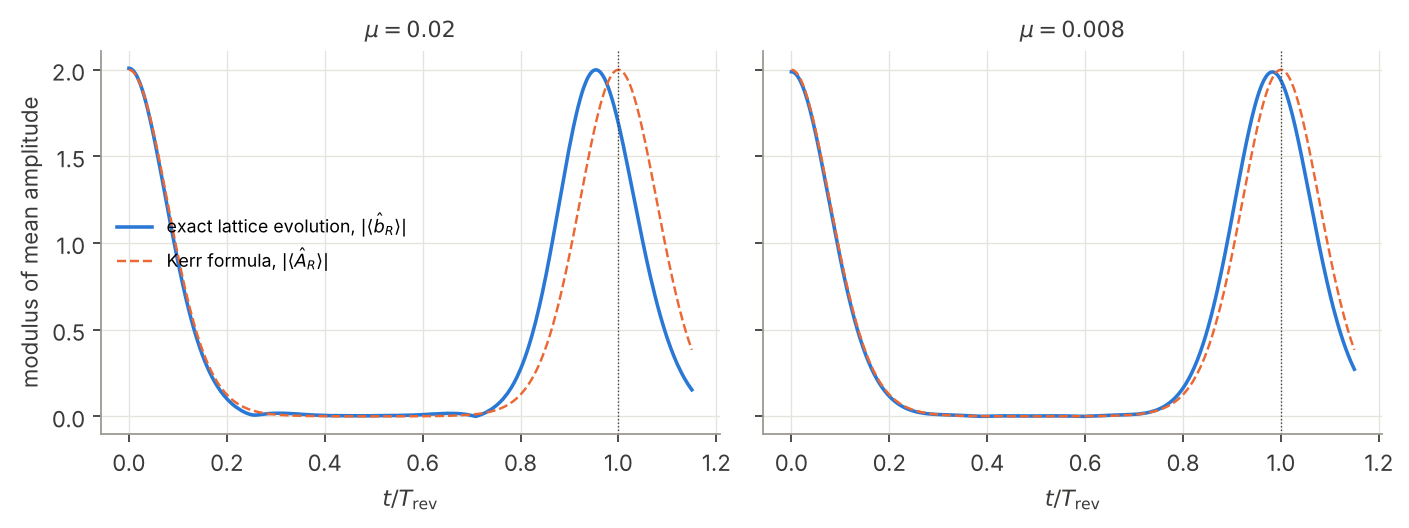}
\caption{Collapse and revival of a coherent state with $|\aR|^2=4$, $\aL=0$, for $\theta=0.4$, $\tb=0.2$ ($\nu=0.293$) and $\hbar=m=\omega=1$. Solid: exact evolution under the lattice Hamiltonian $H^0_\varepsilon$, starting from the bare coherent state sampled on the lattice, observable $|\moy{\bR}|$, with $\bR$ built from the lattice momenta $p^\varepsilon$; box of half-width $7.5\,\lambda$. Dashed: \cref{eq:kerr}.}
\label{fig:revival}
\end{figure}

The lattice turns the oscillator into a Kerr medium (\cref{thm:kerr}). A coherent state first dephases: its mean position collapses on a time of order $(\mu W_0|\alpha|)^{-1}$, without any loss of energy~\cite{Eberly,Milburn}. It then revives near $T_{\rm rev}=8\pi/[\mu W_0(1-\nu)]$, and at $T_{\rm rev}/2$ it passes through a Schrödinger cat state made of two packets at opposite points of the orbit~\cite{YurkeStoler}. \Cref{fig:revival} shows that this picture survives in the exact lattice dynamics, with a revival slightly earlier than predicted (\cref{rem:kerrvalid}). Since $T_{\rm rev}$ depends on $\nu$, the revival time is itself a probe of noncommutativity.

\subsection{Thermodynamics}\label{sec:thermo}

We first treat the symmetric-difference Hamiltonian $H_\varepsilon$, whose four branches have a direct thermodynamic signature. Let $\beta=1/\kB T$ and
\[
\tau_a=\frac{\beta\hbar\omega_a}{2}\quad(a=R,L),\qquad \tau'=\frac{\beta\hbar\omega'}{2},\qquad \omega'=\sqrt{\omega_R\omega_L}.
\]

\begin{proposition}[Free energy; formal]\label{prop:thermo}
In the regime $\kB T\ll\hbar W_0/\mu$, the free energy of the lattice Hamiltonian $H^0_\varepsilon$ is
\begin{keybox}
\begin{equation}
F=-\kB T\ln\big(2\,e^{-\beta F_S}+2\,e^{-\beta F_D}\big)+O(\mu^2),
\label{eq:Ftot}
\end{equation}
\end{keybox}
\noindent where the smooth and doubler contributions are
\begin{align}
F_S&=\kB T\sum_{a=R,L}\ln\big(2\sinh \tau_a\big)\nonumber\\&\quad-\frac{\hbar W_0\mu}{16}\big(\coth \tau_R+\coth \tau_L\big)^2+\frac{\hbar W_0\mu\,\nu}{16}\big(\csch^2\tau_R-\csch^2\tau_L\big),\label{eq:FS}\\
F_D&=2\kB T\ln\big(2\sinh \tau'\big)-\frac{\hbar W_0\mu}{4}\coth^2\tau'.\label{eq:FD}
\end{align}
\end{proposition}

\begin{proof}
By \cref{thm:asympt}, the partition function is the sum of the contributions of the four wells, up to exponentially small terms; the well $(\pi,\pi)$ is isospectral to $(0,0)$, and $(0,\pi)$ to $(\pi,0)$. This gives the factors $2$. Within each branch, first-order thermodynamic perturbation theory gives $F_{\rm br}=F_{\rm br}^{(0)}+\varepsilon^2\moy{W}_{\rm br}+O(\varepsilon^4)$, where $\moy{\cdot}_{\rm br}$ is the thermal average in the harmonic model. Off-diagonal terms have zero thermal average.

\par In the smooth branch, the modes $R$ and $L$ are independent Bose oscillators with $\moy{N_a}=n_a$, $\moy{N_a^2}=2n_a^2+n_a$ and $n_a+\frac12=\frac12\coth \tau_a$. Hence
\[
\moy{(N+1)(N+2)+2\NR\NL}=2(n_R+n_L+1)^2=\tfrac12(\coth \tau_R+\coth \tau_L)^2,
\]
\[
\moy{(\NR-\NL)(N+1)}=2\big[n_R(n_R+1)-n_L(n_L+1)\big]=\tfrac12\big(\csch^2\tau_R-\csch^2\tau_L\big),
\]
and \cref{eq:W0} with $\varepsilon^2g=\hbar W_0\mu$, $\varepsilon^2c=\hbar W_0\mu\nu$ gives \cref{eq:FS}.

\par For the doubler branch, note that in \cref{eq:pibranch}, $J_x^2-J_y^2$ is traceless on each shell and $\operatorname{tr}J_z^2=j(j+1)(2j+1)/3$. The shell average of $P_nW'P_n$ is therefore $-\frac g{12}(2n^2+4n+3)$. This is also the shell average of $-\frac g4(N_{x'}^2+N_{x'}+N_{y'}^2+N_{y'}+1)$, whose thermal average for independent Bose modes of frequency $\omega'$ is $-\frac g4\coth^2\tau'$, since $\moy{N^2+N}=\frac12\csch^2\tau'$. This gives \cref{eq:FD}.
\end{proof}

\begin{figure}[t]
\centering
\includegraphics[width=0.96\linewidth]{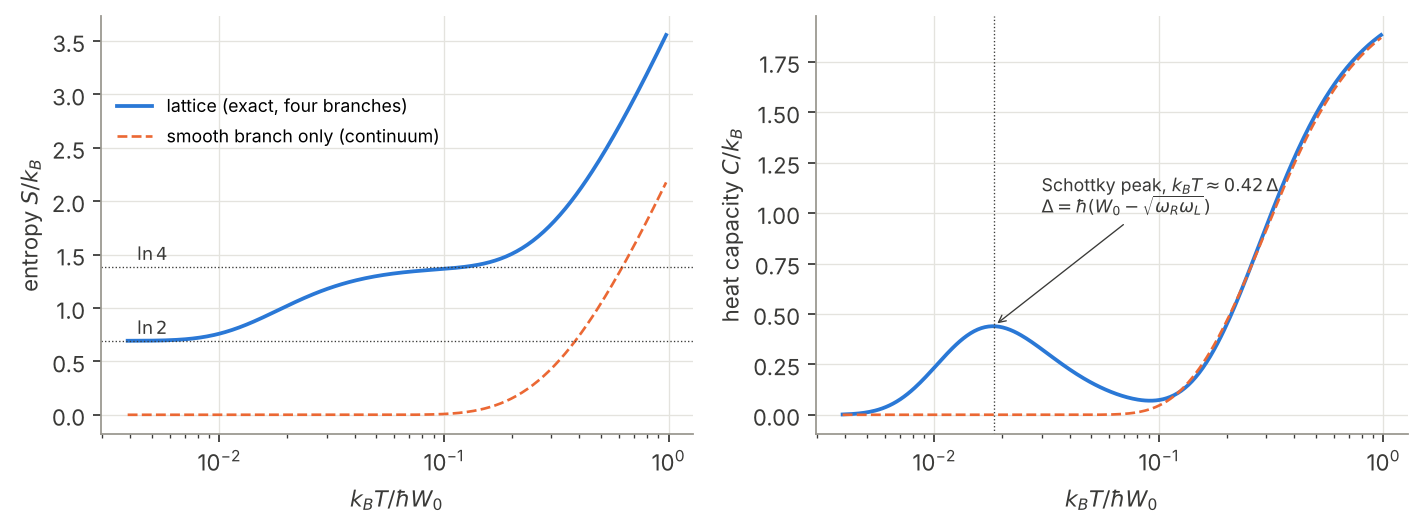}
\caption{Entropy and heat capacity of the lattice oscillator for $\theta=0.4$, $\tb=0.2$ ($\nu=0.293$), $\mu=0.02$, $\hbar=m=\omega=1$. Solid: exact lattice spectrum (four branches). Dashed: smooth branch only, i.e.\ the continuum description. The lattice shows the residual entropy $\kB\ln2$, the plateau $\kB\ln4$, and the Schottky peak at $\kB T\simeq0.42\,\Delta$, with $\Delta=0.044\,\hbar W_0$.}
\label{fig:thermo}
\end{figure}

For $\mu=0.02$ and $\kB T\le\hbar W_0$, \cref{eq:Ftot} agrees with the exact lattice free energy to within $3\times10^{-5}\hbar W_0$ at $\kB T=0.2\,\hbar W_0$ and $1.1\times10^{-3}\hbar W_0$ at $\kB T=\hbar W_0$, as expected for an $O(\mu^2)$ error. \Cref{prop:thermo} uses the first-order formulas for all thermally populated levels, $n\lesssim\kB T/\hbar W_0$, whose relative corrections are of order $\mu n$; \cref{thm:asympt} controls only fixed levels, so the uniformity in $n$ needed for the thermal sum is not proved. The numerical agreement supports \cref{eq:Ftot} for $\kB T\lesssim\hbar W_0$, and the classical regime (iii) below should be regarded as an extrapolation. \Cref{prop:thermo} has three physical consequences, illustrated in \cref{fig:thermo}.

\begin{enumerate}[label=(\roman*)]
\item \textbf{Residual entropy.} For $\nu\neq0$, the ground state is the twofold degenerate doubler state (\cref{cor:gs}). For temperatures above the exponentially small tunnelling splittings, the entropy therefore tends to $S=\kB\ln2$ as $T\to0$, whereas the continuum oscillator has $S\to0$.

\item \textbf{Schottky anomaly.} The first-order corrections to the two ground-state energies are equal, so, provided $\Delta\gg K\mu^2\hbar W_0$ (i.e.\ $\nu^2\gg\mu^2$, as in \cref{cor:gs}), the gap between the doubler and smooth ground states is
\[
\Delta=\hbar\big(W_0-\sqrt{\omega_R\omega_L}\big)+O(\mu^2)\simeq\tfrac12\hbar W_0\nu^2\qquad(\nu\to0).
\]
Two doubly degenerate levels separated by $\Delta$ produce a Schottky peak in the heat capacity, of height $\simeq0.44\,\kB$ at $\kB T\simeq0.42\,\Delta$, while the entropy rises from $\kB\ln2$ to $\kB\ln4$. Since $\Delta$ depends only on $\nu$, the position of this peak measures the effective magnetic field $\Ot$.

\item \textbf{Classical regime.} For $\hbar\omega_{R,L}\ll\kB T\ll\hbar W_0/\mu$, $\coth\tau\simeq1/\tau$ and $\csch^2\tau\simeq1/\tau^2$. All four branches then have the same free energy, and
\[
F\simeq-\kB T\ln4+2\kB T\ln\frac{\hbar\sqrt{\omega_R\omega_L}}{\kB T}-\frac{\varepsilon^2g\,(\kB T)^2}{\hbar^2\omega_R\omega_L},\qquad
C\simeq2\kB\Big[1+\frac{\varepsilon^2m\Ob^2\,\kB T}{\hbar^2\big(1-\theta\tb/4\hbar^2\big)^2}\Big].
\]
The lattice raises the heat capacity above the Dulong--Petit value $2\kB$ by a term linear in $T$, the signature of the softening of \cref{sec:interpretation}. This term grows as $(1-\theta\tb/4\hbar^2)^{-2}$, another sign that lattice effects are strongest near the critical line. The constant $-\kB T\ln4$ counts the four branches and shifts the entropy by $\kB\ln4$ with respect to the continuum.
\end{enumerate}
For the Wilson-improved Hamiltonian $H^{\rm W}_\varepsilon$ only the smooth branch remains: by \cref{prop:wilson}, $F^{\rm W}=F_S$ with the coefficient $\frac{1}{16}$ of $(\coth \tau_R+\coth \tau_L)^2$ replaced by $\frac1{64}$, and the residual entropy, the Schottky anomaly and the $\kB\ln4$ offset disappear. These three effects are therefore signatures of the doublers, while the softening of the oscillator survives in both discretisations.

%=====================================================================
\section{Conclusion and outlook}\label{sec:conclusion}
%=====================================================================

We have given a complete treatment of the harmonic oscillator on a square lattice in a noncommutative phase space, with the lattice placed on the unique $C_4$-covariant Bopp variables. The continuum Hamiltonian is diagonalised by circular ladder operators. The lattice correction has an explicit normal form with a $C_4$ selection rule and three first-order resonant curves. Dressed ladder operators diagonalise the Hamiltonian to order $\varepsilon^2$; off resonance the spectrum is given in closed form, and at resonance it reduces to explicit finite matrices. A semiclassical harmonic approximation in quasi-momentum space proves that these formulas are asymptotic to the true lattice spectrum for $|\nu|<1$, and reveals two doubler branches that contain the ground state as soon as $\tb\neq-m^2\omega^2\theta$. The symmetric-difference model therefore does not reduce to the continuum oscillator as $\varepsilon\to0$; a Wilson term removes the doublers and restores the correct continuum limit, while changing the order-$\varepsilon^2$ kinetic coefficients. On that line the problem is solved by Mathieu functions. The eigenfunctions are complex Hermite polynomials with explicit polynomial corrections, and the coherent states exhibit Larmor precession, minimal uncertainty on the critical line and Kerr revivals.

\paragraph{The physical picture.} Three short-distance scales compete in this model: the noncommutativity parameters $\theta$ and $\tb$, which act together as an effective magnetic field, and the lattice spacing $\varepsilon$, which imposes a maximal momentum. Their interplay produces effects that neither modification produces alone: the lattice weakens the effective field, the square symmetry selects the resonances $\nu=0,\pm\frac12$, and the doubler branches, whose frequency is the geometric mean of the two Larmor-split frequencies, become the lowest states as soon as the effective field is non-zero. With symmetric differences, these doublers leave a clear thermodynamic signature, a residual entropy $\kB\ln2$ and a Schottky peak whose position measures the effective field.

\paragraph{The critical line.} At $\theta\tb=4\hbar^2$ one mode becomes soft. At $\varepsilon=0$ this mode is a redundancy of the Bopp representation: the physical system has one degree of freedom on the plane $[X,Y]=i\theta$, the critical point of~\cite{NP,BNS}, and its coherent states are minimal both in position and in momentum, like those of the lowest Landau level~\cite{YinZhang,BenGeloun}. We have shown that this minimality survives the lattice at first order (\cref{prop:latunc}). The lattice, however, acts on the auxiliary variables and couples the hidden mode (\cref{rem:hidden}). Near the critical line, lattice effects are therefore strongest: perturbation theory fails, and the lattice correction to the heat capacity grows as $(1-\theta\tb/4\hbar^2)^{-2}$.

\paragraph{Orders of magnitude.} The resonances $\nu=\pm\frac12$ require $|\tb+m^2\omega^2\theta|$ of order $\hbar m\omega$, and the critical line requires $\theta\tb=4\hbar^2$. For a fundamental noncommutativity these values are presumably out of reach; experimental bounds such as $\sqrt{\tb}\lesssim1\,$meV$/c$, from the gravitational quantum well of neutrons~\cite{Bertolami2005}, constrain $\tb$, and the corresponding regimes are best regarded as mathematical. In effective realisations, on the other hand, they are natural. For kinetic momenta, $\tb=\hbar QB$, and $\nu=\frac12$ corresponds to the cyclotron frequency $QB/m=2\omega/\sqrt3$; for guiding-centre coordinates in a strong magnetic field, $\theta=\ell_B^2$. Cold atoms in optical lattices with synthetic gauge fields~\cite{Dalibard} allow the trap frequency, the effective field and the lattice spacing to be tuned independently, although there the hopping is usually Peierls-substituted, whereas the present model discretises the auxiliary canonical momenta.

\paragraph{Open problems.} Several questions remain: a non-perturbative treatment of the critical line $|\nu|=1$, presumably of Harper type~\cite{Harper,Hofstadter}; the second-order corrections to the doubler spectrum and to the revival times; a comparison with Peierls-substituted hopping; a classification of linear realisations beyond the Bopp class and of their lattice versions; uniform control of the thermal sums; and the extension to higher dimensions and to field theory, where the oscillator term of~\cite{LangmannSzabo,GrosseWulkenhaar} could be studied on the lattice.

%=====================================================================
\section*{Code and data availability}
\addcontentsline{toc}{section}{Code and data availability}
%=====================================================================

All numerical results of this paper (\cref{fig:plane,fig:mathieu,fig:revival,fig:thermo}, \cref{tab:branches}, and the numerical values quoted in \cref{rem:universal,rem:kerrvalid} and in \cref{sec:thermo}) were obtained by exact diagonalisation of the lattice Hamiltonians with sparse-matrix methods. A Mathematica script that reproduces all of them is provided as supplementary material.

%=====================================================================

\appendix
%=====================================================================
\section{Commutators for the dressed operators}\label{app:AL}
%=====================================================================

Let $\beta=\frac g4-\frac c8$, $\gamma=\frac g4+\frac c8$, and let $\kappa_d$ denote the coefficient of $W_d$ in \cref{tab:W}. By \cref{lem:ladder}(b):
\begin{itemize}
\item $(1,1)$: $[\bR,W]=\frac g2\bLd+2\beta\bRd\bLd\bR+\gamma\bLdp2\bL$, $[\bR,W\dg]=\beta\bR^2\bL$, $[\bL,W]=\frac g2\bRd+\beta\bRdp2\bR+2\gamma\bRd\bLd\bL$, $[\bL,W\dg]=\gamma\bR\bL^2$; all divided by $2\hbar W_0$;
\item $(2,2)$: $[\bR,W]=2\kappa_{22}\bRd\bLdp2$ and $[\bL,W]=2\kappa_{22}\bRdp2\bLd$, divided by $4\hbar W_0$;
\item $(2,-2)$: $[\bR,W]=2\kappa_{2,-2}\bRd\bL^2$ and $[\bL,W\dg]=2\kappa_{2,-2}\bLd\bR^2$, divided by $\mp4\hbar\Ot/m$;
\item $(3,-1)$: $[\bR,W]=3\kappa_{31}\bRdp2\bL$ and $[\bL,W\dg]=\kappa_{31}\bR^3$, divided by $\hbar(3\omega_R-\omega_L)$;
\item $(1,-3)$: $[\bR,W]=\kappa_{13}\bL^3$ and $[\bL,W\dg]=3\kappa_{13}\bLdp2\bR$, divided by $\hbar(\omega_R-3\omega_L)$;
\item $(4,0)$: $[\bR,W]=4\kappa_{40}\bRdp3$, divided by $4\hbar\omega_R$, which gives $-\frac{m\Ob\omega}{48\Omega}\bRdp3$; $(0,4)$: $[\bL,W]=4\kappa_{04}\bLdp3$, divided by $4\hbar\omega_L$, which gives $-\frac{m\Ob\omega}{48\Omega}\bLdp3$.
\end{itemize}
All other commutators vanish. Terms with $W_d$ enter $[b,S]$ with a plus sign and terms with $W_d\dg$ with a minus sign, which yields \cref{eq:AR,eq:AL}.

\section{Quasi-resonant regimes and Cartesian eigenfunctions}\label{app:resonant}

This appendix collects three results that complete \cref{sec:resonant,sec:eigenfunctions} but are not needed for the main line of the paper.

\begin{proposition}[Quasi-degenerate shells and the LMG model; formal]\label{prop:LMG}
Let $|\nu|$ be small and $\mathcal R=\{(2,-2)\}$. On the shell $n$ (spin $j=n/2$), the dressed Hamiltonian is the Lipkin--Meshkov--Glick Hamiltonian
\[
H^{(n)}=\hbar W_0(n+1)-\frac{\varepsilon^2g}{8}\big(n^2+2n+2\big)-h_nJ_z-\Gamma J_x^2,
\]
with
\[
h_n=2\hbar W_0\nu\Big[1-\frac{\mu(n+1)}{8}\Big],\qquad \Gamma=\frac{\varepsilon^2g}{2}.
\]
As $h_n/\Gamma\to0$ at fixed $n$, the eigenvalues $\pm M$ of $J_x$ ($M\ge\frac12$) split by
\begin{equation}
\Delta_M=\frac{2(h_n/2)^{2M}}{\Gamma^{2M-1}[(2M-1)!]^2}\,\frac{(j+M)!}{(j-M)!}\Big[1+O\big((h_n/\Gamma)^2\big)\Big],
\label{eq:tunnel}
\end{equation}
in particular $\Delta_j=\frac{2n\Gamma}{(n-1)!}\big(\frac{h_n}{2\Gamma}\big)^n[1+O((h_n/\Gamma)^2)]$. For $M=\frac12$ the splitting is of first order, $\Delta_{1/2}=h_n(j+\frac12)$. The splitting formula is obtained by degenerate perturbation theory of order $2M$ along a single chain of states, as in~\cite{Garanin}. 
\end{proposition}

\begin{proof}
We have $H_0=\hbar W_0(N+1)-2\hbar W_0\nu J_z$. The $c$-part of $\Dg$ is $\frac c4J_z(N+1)$, and the $g$-part is treated as in \cref{prop:nu0}; with \cref{lem:id}(b) this gives $H^{(n)}$.
For the splitting, $-\Gamma J_x^2$ has doubly degenerate eigenvalues $-\Gamma M^2$. In its eigenbasis, $J_z$ connects $M$ only with $M\pm1$, with matrix elements of modulus $\frac12\sqrt{j(j+1)-M(M\pm1)}$. The doublet $\pm M$ is first coupled at order $2M$, through the unique chain $M\to M-1\to\cdots\to-M$. The effective coupling is the product of the $2M$ matrix elements of $h_nJ_z$ divided by the $2M-1$ denominators $\Gamma(M^2-k^2)$~\cite{Garanin}, with relative corrections $O((h_n/\Gamma)^2)$. The identities
\[
\prod_{k=-M}^{M-1}\sqrt{(j-k)(j+k+1)}=\frac{(j+M)!}{(j-M)!},\qquad \prod_{k=-M+1}^{M-1}(M^2-k^2)=[(2M-1)!]^2
\]
then give \cref{eq:tunnel}.
\end{proof}

\begin{proposition}[The $1{:}3$ resonance with detuning; formal]\label{prop:13}
Let $\nu$ be close to $\frac12$ and $\mathcal R=\{(3,-1)\}$. The dressed Hamiltonian commutes with $\Lambda=N_R^A+3N_L^A$. On the sector spanned by $\ket{\Lambda-3j,j}_A$, $0\le j\le\lfloor \Lambda/3\rfloor$, it is the real tridiagonal matrix
\[
H^{(\Lambda)}_{jj}=E_{\Lambda-3j,\,j},\qquad H^{(\Lambda)}_{j,j-1}=\frac{\hbar W_0\mu(2-\nu)}{24}\sqrt{(\Lambda-3j+1)(\Lambda-3j+2)(\Lambda-3j+3)\,j},
\]
where $E$ is given by \cref{eq:spectrum} at the actual value of $\nu$. These formulas contain no denominator $1-2\nu$; for fixed $\Lambda$ they hold uniformly in $\nu$ near $\frac12$, with an error $O(\mu^2\Lambda^3)$ in units of $\hbar W_0$ (formal). When $|1-2\nu|\gg\mu \Lambda^2$ they reduce to \cref{thm:spectrum}. The case $\nu\approx-\frac12$ follows by exchanging $R$ and $L$.
\end{proposition}

\begin{proof}
$\ARdp3\AL$ preserves $\Lambda$. By \cref{lem:id}(b), $\varepsilon^2\big(\frac g{12}-\frac c{24}\big)=\hbar W_0\mu\,\frac{2-\nu}{24}$, and $(\bRd)^3\bL\ket{n_R,n_L}=\sqrt{(n_R+1)(n_R+2)(n_R+3)\,n_L}\,\ket{n_R+3,n_L-1}$. If $|1-2\nu|\gg\mu \Lambda^2$, the off-diagonal elements are small compared with the gaps $2\hbar W_0|1-2\nu|$ between consecutive diagonal entries, and second-order perturbation theory reproduces \cref{eq:spectrum} up to $O(\mu^2)$.
\end{proof}

\begin{proposition}[The line $\nu=0$: Hermite form; formal]\label{prop:hermite0}
For $\nu=0$, the first-order eigenfunctions are $\phi^\varepsilon_{n_x}(\xi_x)\,\phi^\varepsilon_{n_y}(\xi_y)$, with $\mathcal N_n=(2^nn!\sqrt\pi\lambda)^{-1/2}$ and
\begin{multline*}
\phi^\varepsilon_n=\mathcal N_ne^{-\xi^2/2}\Big[H_n+\mu\Big(\frac{H_{n+4}}{384}-\frac{2n+3}{48}H_{n+2}\\
+\frac{(2n-1)n(n-1)}{12}H_{n-2}-\frac{n(n-1)(n-2)(n-3)}{24}H_{n-4}\Big)\Big]+O(\mu^2).
\end{multline*}
\end{proposition}

\begin{proof}
Each Cartesian mode carries $\hbar W_0(a\dg a+\frac12)-\frac{\varepsilon^2g}{24}(a\dg-a)^4$. Let $Q=(a\dg-a)^2=a^{\dagger2}+a^2-(2N+1)$. Then
\begin{gather*}
\bra{n+4}Q^2\ket n=\sqrt{\up n4},\qquad \bra{n+2}Q^2\ket n=-(4n+6)\sqrt{\up n2},\\
\bra{n-2}Q^2\ket n=-(4n-2)\sqrt{\dn n2},\qquad \bra{n-4}Q^2\ket n=\sqrt{\dn n4}.
\end{gather*}
The denominators $\mp k\hbar W_0$ give the coefficients $\frac\mu{96}$, $-\frac{\mu(2n+3)}{24}$, $\frac{\mu(2n-1)}{24}$ and $-\frac{\mu}{96}$, each multiplied by the square root above. Finally, $\sqrt{\up nk}\,\phi_{n+k}=\mathcal N_n2^{-k/2}H_{n+k}e^{-\xi^2/2}$ and $\sqrt{\dn nk}\,\phi_{n-k}=\mathcal N_n2^{k/2}\dn nk\,H_{n-k}e^{-\xi^2/2}$.
\end{proof}

%=====================================================================


\begin{thebibliography}{99}\small
\setlength{\itemsep}{2pt}
\bibitem{Snyder} H. S. Snyder, \emph{Quantized space-time}, Phys. Rev. \textbf{71}, 38 (1947). \doi{10.1103/PhysRev.71.38}
\bibitem{Yang} C. N. Yang, \emph{On quantized space-time}, Phys. Rev. \textbf{72}, 874 (1947). \doi{10.1103/PhysRev.72.874}
\bibitem{DFR} S. Doplicher, K. Fredenhagen and J. E. Roberts, \emph{The quantum structure of spacetime at the Planck scale and quantum fields}, Commun. Math. Phys. \textbf{172}, 187 (1995). \doi{10.1007/BF02104515}
\bibitem{SW} N. Seiberg and E. Witten, \emph{String theory and noncommutative geometry}, JHEP \textbf{09}, 032 (1999). \doi{10.1088/1126-6708/1999/09/032}
\bibitem{DN} M. R. Douglas and N. A. Nekrasov, \emph{Noncommutative field theory}, Rev. Mod. Phys. \textbf{73}, 977 (2001). \doi{10.1103/RevModPhys.73.977}
\bibitem{Szabo} R. J. Szabo, \emph{Quantum field theory on noncommutative spaces}, Phys. Rept. \textbf{378}, 207 (2003). \doi{10.1016/S0370-1573(03)00059-0}
\bibitem{LangmannSzabo} E. Langmann and R. J. Szabo, \emph{Duality in scalar field theory on noncommutative phase spaces}, Phys. Lett. B \textbf{533}, 168 (2002). \doi{10.1016/S0370-2693(02)01650-7}
\bibitem{GrosseWulkenhaar} H. Grosse and R. Wulkenhaar, \emph{Renormalisation of $\phi^4$-theory on noncommutative $\mathbb R^4$ in the matrix base}, Commun. Math. Phys. \textbf{256}, 305 (2005). \doi{10.1007/s00220-004-1285-2}
\bibitem{NP} V. P. Nair and A. P. Polychronakos, \emph{Quantum mechanics on the noncommutative plane and sphere}, Phys. Lett. B \textbf{505}, 267 (2001). \doi{10.1016/S0370-2693(01)00339-2}
\bibitem{Gamboa} J. Gamboa, M. Loewe, F. Méndez and J. C. Rojas, \emph{The Landau problem and noncommutative quantum mechanics}, Mod. Phys. Lett. A \textbf{16}, 2075 (2001). \doi{10.1142/S0217732301005345}
\bibitem{Bastos2008} C. Bastos, O. Bertolami, N. C. Dias and J. N. Prata, \emph{Weyl--Wigner formulation of noncommutative quantum mechanics}, J. Math. Phys. \textbf{49}, 072101 (2008). \doi{10.1063/1.2944996}
\bibitem{Zhang2004} J.-z. Zhang, \emph{Fractional angular momentum in non-commutative spaces}, Phys. Lett. B \textbf{584}, 204 (2004). \doi{10.1016/j.physletb.2004.01.049}
\bibitem{Scholtz2009} F. G. Scholtz, L. Gouba, A. Hafver and C. M. Rohwer, \emph{Formulation, interpretation and application of non-commutative quantum mechanics}, J. Phys. A \textbf{42}, 175303 (2009). \doi{10.1088/1751-8113/42/17/175303}
\bibitem{BNS} S. Bellucci, A. Nersessian and C. Sochichiu, \emph{Two phases of the noncommutative quantum mechanics}, Phys. Lett. B \textbf{522}, 345 (2001). \doi{10.1016/S0370-2693(01)01304-1}
\bibitem{YinZhang} Q.-j. Yin and J.-z. Zhang, \emph{Coherent states of the deformed Heisenberg--Weyl algebra in noncommutative space}, Phys. Lett. B \textbf{613}, 91 (2005). \doi{10.1016/j.physletb.2005.03.040}
\bibitem{BenGeloun} J. Ben Geloun and F. G. Scholtz, \emph{Coherent states in noncommutative quantum mechanics}, J. Math. Phys. \textbf{50}, 043505 (2009). \doi{10.1063/1.3105926}
\bibitem{Wilson} K. G. Wilson, \emph{Confinement of quarks}, Phys. Rev. D \textbf{10}, 2445 (1974). \doi{10.1103/PhysRevD.10.2445}
\bibitem{KogutSusskind} J. Kogut and L. Susskind, \emph{Hamiltonian formulation of Wilson's lattice gauge theories}, Phys. Rev. D \textbf{11}, 395 (1975). \doi{10.1103/PhysRevD.11.395}
\bibitem{NN} H. B. Nielsen and M. Ninomiya, \emph{Absence of neutrinos on a lattice (I)}, Nucl. Phys. B \textbf{185}, 20 (1981). \doi{10.1016/0550-3213(81)90361-8}
\bibitem{Biedenharn} L. C. Biedenharn, \emph{The quantum group $SU_q(2)$ and a $q$-analogue of the boson operators}, J. Phys. A \textbf{22}, L873 (1989). \doi{10.1088/0305-4470/22/18/004}
\bibitem{Chalbaud} E. Chalbaud, J.-P. Gallinar and G. Mata, \emph{The quantum harmonic oscillator on a lattice}, J. Phys. A \textbf{19}, L385 (1986). \doi{10.1088/0305-4470/19/7/004}
\bibitem{Valiente} M. Valiente, \emph{Lattice oscillator model, scattering theory and a many-body problem}, J. Phys. A \textbf{44}, 465303 (2011). \doi{10.1088/1751-8113/44/46/465303}
\bibitem{Aunola} M. Aunola, \emph{Quantum harmonic oscillator on a lattice}, preprint (2002). \arxiv{math-ph/0207038}
\bibitem{AMNS} J. Ambjørn, Y. M. Makeenko, J. Nishimura and R. J. Szabo, \emph{Lattice gauge fields and discrete noncommutative Yang--Mills theory}, JHEP \textbf{05}, 023 (2000). \doi{10.1088/1126-6708/2000/05/023}
\bibitem{Dalibard} J. Dalibard, F. Gerbier, G. Juzeliūnas and P. Öhberg, \emph{Colloquium: Artificial gauge potentials for neutral atoms}, Rev. Mod. Phys. \textbf{83}, 1523 (2011). \doi{10.1103/RevModPhys.83.1523}
\bibitem{Samary2017} D. Ousmane Samary, S. L. Guedezounme and A. D. Kanfon, \emph{Lattice oscillator model on noncommutative space: eigenvalues problem for the perturbation theory}, Braz. J. Phys. \textbf{49}, 458 (2019). \doi{10.1007/s13538-019-00655-8}
\bibitem{Ito} K. Itô, \emph{Complex multiple Wiener integral}, Japan. J. Math. \textbf{22}, 63 (1952). \doi{10.4099/jjm1924.22.0_63}
\bibitem{Ghanmi} A. Ghanmi, \emph{Operational formulae for the complex Hermite polynomials $H_{p,q}(z,\bar z)$}, Integral Transforms Spec. Funct. \textbf{24}(11), 884 (2013). \doi{10.1080/10652469.2013.772172}
\bibitem{Kato} T. Kato, \emph{Perturbation Theory for Linear Operators}, reprint of the 1980 edition (Springer, Berlin, 1995). \doi{10.1007/978-3-642-66282-9}
\bibitem{BenderWu} C. M. Bender and T. T. Wu, \emph{Anharmonic oscillator}, Phys. Rev. \textbf{184}, 1231 (1969). \doi{10.1103/PhysRev.184.1231}
\bibitem{Simon1970} B. Simon, \emph{Coupling constant analyticity for the anharmonic oscillator}, Ann. Phys. \textbf{58}, 76 (1970). \doi{10.1016/0003-4916(70)90240-X}
\bibitem{Schwinger} J. Schwinger, \emph{On angular momentum}, U.S. Atomic Energy Commission Report NYO-3071 (1952); reprinted in L. C. Biedenharn and H. van Dam (eds.), \emph{Quantum Theory of Angular Momentum} (Academic Press, New York, 1965).
\bibitem{Garanin} D. A. Garanin, \emph{Spin tunnelling: a perturbative approach}, J. Phys. A \textbf{24}, L61 (1991). \doi{10.1088/0305-4470/24/2/002}
\bibitem{Simon1983} B. Simon, \emph{Semiclassical analysis of low lying eigenvalues. I. Non-degenerate minima: asymptotic expansions}, Ann. Inst. H. Poincaré A \textbf{38}, 295 (1983). \lnk{http://www.numdam.org/item/AIHPA_1983__38_3_295_0/}{numdam:AIHPA\_1983\_\_38\_3\_295\_0}
\bibitem{HelfferSjostrand} B. Helffer and J. Sjöstrand, \emph{Multiple wells in the semi-classical limit I}, Comm. Partial Differential Equations \textbf{9}, 337 (1984). \doi{10.1080/03605308408820335}
\bibitem{HelfferRobert} B. Helffer and D. Robert, \emph{Puits de potentiel généralisés et asymptotique semi-classique}, Ann. Inst. H. Poincaré Phys. Théor. \textbf{41}, 291 (1984). \lnk{http://www.numdam.org/item/AIHPA_1984__41_3_291_0/}{numdam:AIHPA\_1984\_\_41\_3\_291\_0}
\bibitem{Helffer} B. Helffer, \emph{Semi-Classical Analysis for the Schrödinger Operator and Applications}, Lecture Notes in Math. \textbf{1336} (Springer, Berlin, 1988). \doi{10.1007/BFb0078115}
\bibitem{DimassiSjostrand} M. Dimassi and J. Sjöstrand, \emph{Spectral Asymptotics in the Semi-Classical Limit}, London Math. Soc. Lecture Note Ser. \textbf{268} (Cambridge University Press, 1999). \doi{10.1017/CBO9780511662195}
\bibitem{ReedSimon} M. Reed and B. Simon, \emph{Methods of Modern Mathematical Physics IV: Analysis of Operators} (Academic Press, New York, 1978).
\bibitem{DLMF} F. W. J. Olver \emph{et al.} (eds.), \emph{NIST Digital Library of Mathematical Functions}, Chapter 28: Mathieu functions and Hill's equation. \lnk{https://dlmf.nist.gov/28}{dlmf.nist.gov/28}
\bibitem{KLS} R. Koekoek, P. A. Lesky and R. F. Swarttouw, \emph{Hypergeometric Orthogonal Polynomials and Their $q$-Analogues} (Springer, Berlin, 2010). \doi{10.1007/978-3-642-05014-5}
\bibitem{Koornwinder} T. H. Koornwinder, \emph{Krawtchouk polynomials, a unification of two different group theoretic interpretations}, SIAM J. Math. Anal. \textbf{13}, 1011 (1982). \doi{10.1137/0513072}
\bibitem{Glauber} R. J. Glauber, \emph{Coherent and incoherent states of the radiation field}, Phys. Rev. \textbf{131}, 2766 (1963). \doi{10.1103/PhysRev.131.2766}
\bibitem{Perelomov} A. Perelomov, \emph{Generalized Coherent States and Their Applications} (Springer, Berlin, 1986). \doi{10.1007/978-3-642-61629-7}
\bibitem{Fock} V. Fock, \emph{Bemerkung zur Quantelung des harmonischen Oszillators im Magnetfeld}, Z. Phys. \textbf{47}, 446 (1928). \doi{10.1007/BF01390750}
\bibitem{Darwin} C. G. Darwin, \emph{The diamagnetism of the free electron}, Proc. Camb. Phil. Soc. \textbf{27}, 86 (1931). \doi{10.1017/S0305004100009373}
\bibitem{Kempf95} A. Kempf, G. Mangano and R. B. Mann, \emph{Hilbert space representation of the minimal length uncertainty relation}, Phys. Rev. D \textbf{52}, 1108 (1995). \doi{10.1103/PhysRevD.52.1108}
\bibitem{Bertolami2005} O. Bertolami, J. G. Rosa, C. M. L. de Aragão, P. Castorina and D. Zappalà, \emph{Noncommutative gravitational quantum well}, Phys. Rev. D \textbf{72}, 025010 (2005). \doi{10.1103/PhysRevD.72.025010}
\bibitem{Eberly} J. H. Eberly, N. B. Narozhny and J. J. Sanchez-Mondragon, \emph{Periodic spontaneous collapse and revival in a simple quantum model}, Phys. Rev. Lett. \textbf{44}, 1323 (1980). \doi{10.1103/PhysRevLett.44.1323}
\bibitem{Milburn} G. J. Milburn, \emph{Quantum and classical Liouville dynamics of the anharmonic oscillator}, Phys. Rev. A \textbf{33}, 674 (1986). \doi{10.1103/PhysRevA.33.674}
\bibitem{YurkeStoler} B. Yurke and D. Stoler, \emph{Generating quantum mechanical superpositions of macroscopically distinguishable states via amplitude dispersion}, Phys. Rev. Lett. \textbf{57}, 13 (1986). \doi{10.1103/PhysRevLett.57.13}
\bibitem{Harper} P. G. Harper, \emph{Single band motion of conduction electrons in a uniform magnetic field}, Proc. Phys. Soc. A \textbf{68}, 874 (1955). \doi{10.1088/0370-1298/68/10/304}
\bibitem{Hofstadter} D. R. Hofstadter, \emph{Energy levels and wave functions of Bloch electrons in rational and irrational magnetic fields}, Phys. Rev. B \textbf{14}, 2239 (1976). \doi{10.1103/PhysRevB.14.2239}
\end{thebibliography}
\end{document}